\documentclass[a4paper,11pt]{article}
\usepackage{jheppub} 
\usepackage{lineno}
\usepackage{graphicx}

\def\({\left(}
\def\){\right)}
\def\[{\left[}
\def\]{\right]}
\def\<{\langle}
\def\>{\rangle}

\def\nn {\nonumber}

\newcommand{\feynpdf}[2][80pt]{
    \vcenter{\hbox{\includegraphics[width=#1]{#2}}}}
\newcommand{\symfactor}[1]{\frac{1}{|\text{Aut}(#1)|}}

\title{Nuggets of Positivity: Panning the Six-Point Amplitude in a Single Goldstone EFT}

\author[a]{Stefan Kremminger,}
\author[a]{and Andrew~J.~Tolley}

\affiliation[a]{Abdus Salam Centre for Theoretical Physics, Imperial College, London, SW7 2AZ, UK}

\emailAdd{stefan.kremminger24@imperial.ac.uk, a.tolley@imperial.ac.uk}

\abstract{Unitarity and analyticity are well known to constrain Nambu-Goldstone effective field theories. However, the majority of progress is centred around $2\rightarrow2$ scattering processes, leaving the wealth of information on higher-point amplitudes untouched. We derive nonlinear positivity bounds on the six-point amplitude of a single Nambu-Goldstone boson in a class of tree-level UV completions in $D=4$. The considered model involves $N$ $U(1)$ gauge fields and $N+1$ charged scalars, with general couplings, each of which acquires a nonzero vacuum expectation value leaving a single massless Goldstone. By evaluating the tree-level six-point amplitude of the Goldstone states both in the UV and IR theories we derive constraints on the low-energy expansion coefficients in the form of positive matrices. Since odd-point amplitudes vanish by symmetry considerations, the obtained nonlinear bounds relate different terms in the six-point function. Of the two matrix structures obtained in a previous work from a consideration of a generic scalar UV-completion, one remains positive and can be strengthened, whereas the other loses its natural positivity structure once massive vectors are included. We construct modified matrices that are positive in the present model and reduce to the scalar results when the additional coefficients vanish, thereby remaining consistent with those results. This strongly suggests that they are manifestations of a more general, model-independent statement.}

\begin{document}
\maketitle
\flushbottom
\newpage
\section{Introduction}
A longstanding question in theoretical physics is how the fundamental properties of a theory manifest themselves in physical observables. Among the most fundamental of these is causality, which requires that the response of a system to a perturbation cannot precede the perturbation itself. By no means less relevant for a modern understanding of physics are locality and unitarity, i.e. that an event should only directly influence its vicinity and that probability should be conserved. It turns out that asking how these properties manifest in the S-matrix is a very profound question, unveiling a rich structure on the space of consistent scattering amplitudes. The S-matrix bootstrap tries to uncover this hidden structure and separate the space of all amplitudes into ones that are consistent with said properties and ones that violate them. Although the first steps in this direction have been made in the 1960s already \cite{Mandelstam:1958xc,Mandelstam1959analytic,ChewMandelstam1960,kibble1960kinematics,Yndurain:1969qm,Common:1970ck,ROY1971353,Yndurain:1972ix}, recent years have seen an increased interest in deriving such statements, commonly referred to as S-matrix positivity or bootstrap bounds \cite{pham1985evaluation,Pennington:1994kc,Dita:1998mh,adams2006causality,deRham:2017avq,deRham:2017zjm,deRham:2017xox,Bellazzini_2017,deRham:2018qqo,Doroud_2018,Bellazzini:2020cot,Tolley:2020gtv,Remmen:2020vts,Sinha:2020win,Li:2021lpe,Caron-Huot:2020cmc,Guerrieri_2021,deRham:2022hpx,EliasMiro:2022xaa,de_Rham_2026,Bal:2026kzn,Bocchia:2026lty}.

 Positivity and bootstrap bounds are useful in constraining effective field theories since the full S-matrix becomes well-approximated by the EFT S-matrix at low energies, and the low energy theory inherits the analytic and dispersive structure of the UV. In this way, qualities of the full, high-energy scattering amplitude can be translated into constraints on the EFT parameter space. This approach has been effectively applied to a wide range of physical contexts, covering particle physics, gravitational theories and cosmology \cite{Comellas_1995,Distler_2007,Nicolis_2010,Bellazzini_2016,Cheung_2016,Bonifacio_2016,de_Rham_2017,Cheung_2017,Zhang:2018shp,Henning:2015alf,PhysRevLett.122.241604,Bellazzini_2019,Remmen:2019cyz,Melville_2020,Alberte_2020,Yamashita_2021,Bern:2021ppb,Caron_Huot_2021,deRham:2022gfe,Albert_2022,Albert:2023seb,PhysRevLett.127.081601,H_ring_2024,Bellazzini:2025bay,He:2025gws,Zahed:2026wye,Huang:2026ghg}. However, so far most of the attention has been focussed specifically on $2\rightarrow2$ scattering processes. On a practical level this makes a lot of sense: the kinematic dependence is encoded in terms of only two degrees of freedom, typically chosen as Mandelstam variables $s$ and $t$. The analytic structure of four-point functions is understood relatively well in terms of these. In addition to this, powerful statements have been derived about the Regge-behaviour of these amplitudes \cite{froissart1961asymptotic, Martin:1962rt,Jin:1964zza,Martin:1965jj}, culminating in the famous Froissart-Jin-Martin bound which justifies twice-subtracted fixed-$t$ dispersion relations for theories with a mass gap. Going beyond four particles introduces more kinematic variables, making the amplitude's pole structure significantly murkier. Additionally, since no analogue of the Froissart-Jin-Martin bound is available, it is not clear how to deal with arc contributions when closing integrals in the complex plane, although see \cite{Arkhipov:1980mg}. Although these are noteworthy complications that have long hindered the progress of higher-point positivity bounds, they should rather be seen as technical difficulties than as conceptual impossibilities. It is after all the full S-matrix that is causal, unitary, etc.,  not just its $2\rightarrow2$ sector.

Indeed, there has been an increase in interest in extending the positivity bounds of the S-matrix beyond four particles \cite{Hansen:2014eka,Hansen:2015zga,Chandrasekaran:2018qmx,Cheung:2025krg,Berman:2025owb,Saha:2026ftv,Basile:2026gnd,Cheung:2026lpv,Jeong:2026xzk,Zhang:2026eez,Kremminger:2026edr,Remmen:2026zmd,Backus:2026qdp}. One possible direction to approach higher-point positivity without addressing either of the stated complications is to start with a healthy UV model and expand it in a low-energy limit. Although this process will clearly not give a general EFT, it yields a specific class of healthy IR theories in which one can study higher-point amplitudes. The positive identities derived in this way can then be imposed as constraints on a general EFT, testing whether it admits a UV-completion into the considered type. 

To keep things as simple as possible, we work with a shift-symmetric single scalar EFT. We embed it into a model that involves $N$ $U(1)$ gauge fields as well as $N+1$ charged scalars. We assume that each scalar acquires a nonzero vacuum expectation value and that the charge matrix has full rank. Expanding each scalar around its minimum, the shift-symmetric scalar emerges as the single massless Goldstone mode $\pi$. Up to discrete symmetries, the proposed symmetry breaking pattern is therefore $U(1)^N_\text{local}\times U(1)_\text{global}\rightarrow1$.
This model therefore yields mediating massive spin-1 particles in the six-$\pi$ amplitude, in contrast to prior work \cite{Kremminger:2026edr} which focused on purely scalar theories. Since this model has an additional $\mathbb{Z}_2$ symmetry $\pi\rightarrow-\pi$, it does not admit odd-point scattering amplitudes, reducing the characteristic 'four times six minus five squared' to a positivity statement on the associated six-point coefficient. However, since the positive semidefinite matrices listed in \cite{Kremminger:2026edr} also involve a $2 \times 2$ block that only involves interactions among six particles, we can test whether this structure is robust against exchanging spin-1 particles in the UV. 

Written in terms of the basis of shift-symmetric EFT interactions listed in appendix \ref{appendix basis EFT interactions}, the nonlinear bounds derived on the six-point amplitude are
\begin{equation}\label{intro bound shift sym basis 1}
    \begin{pmatrix}
        \(c_B^{(4)}+4\, a^{(2)}a^{(3)}\)& \(c_C^{(5)}-9\, a^{(2)} a^{(4)} -12\,(a^{(3)})^2\)\\
        \(c_C^{(5)}-9\, a^{(2)} a^{(4)} -12\,(a^{(3)})^2\)& \(-45 c_E^{(6)}+81 c_F^{(6)}+\frac{145}{12} c_G^{(6)}-54 a^{(2)}a^{(5)}+108 a^{(3)} a^{(4)}\)
    \end{pmatrix}\succeq 0,
\end{equation}

\begin{equation}\label{intro bound shift sym basis 2}
    \begin{pmatrix}
        \frac13 c_G^{(6)}& \(\frac12 c_E^{(6)}-\frac{1}{24} c_G^{(6)} +\frac32 a^{(2)}a^{(5)}+\frac32 a^{(3)}a^{(4)}\)\\
        \(\frac12 c_E^{(6)}-\frac{1}{24} c_G^{(6)} +\frac32 a^{(2)}a^{(5)}+\frac32 a^{(3)}a^{(4)}\)& \(c_F^{(6)}+a^{(2)}a^{(5)}+3\, a^{(3)} a^{(4)}\)
    \end{pmatrix}\succeq 0.
\end{equation}

In order to compare these constraints with the bounds derived from a scalar UV, we then project the interactions listed in appendix \ref{appendix basis EFT interactions} onto the basis of the general EFT interactions used in \cite{Kremminger:2026edr}. 
This allows us to check whether the current UV model admits the same positivity structure as a purely scalar UV completion. It turns out that of the two matrices obtained in \cite{Kremminger:2026edr}, one remains positive for this theory. Although the second matrix constructed in \cite{Kremminger:2026edr} does not remain positive here, we construct a modified version which is positive for the present model while reducing to the scalar result when the additional coefficients vanish. This discrepancy can be explained since the projection we use to connect the two models introduces derivative interactions that were not activated by a scalar UV completion. Crucially, bounds from the distinct models agree on the part of EFT parameter space that can be UV-completed into either. Note that this is exactly the kind of structure one expects if the matrices are manifestations of a more general bound in two distinct contexts. It allows us to suggest an adaptation of the matrices, which recovers either bound when restricted to the corresponding part of the EFT parameter space
\begin{equation}\label{intro projected bound 1}
    \begin{pmatrix}
    A^{(2)} & B^{(3)} & B^{(4)}_A+\frac35 B^{(4)}_B\\
    B^{(3)} & C_D^{(4)} &C_E^{(5)}\\
    B^{(4)}_A+\frac35 B^{(4)}_B & C_E^{(5)} &\(\frac65 C_H^{(6)}+\frac{9}{25}C_I^{(6)}+C_J^{(6)}-\frac{1}{135} C_L^{(6)}\)
    \end{pmatrix}\succeq 0,
\end{equation}

\begin{equation}\label{intro projected bound 2}
    \begin{pmatrix}
        A^{(2)} & B_A^{(4)} &B_B^{(4)}\\
        B_A^{(4)} & C_J^{(6)}-\frac{2}{27}C_L^{(6)} &C_H^{(6)}+\frac{1}{18}C_L^{(6)}\\
        B_B^{(4)} &C_H^{(6)}+\frac{1}{18}C_L^{(6)}&C_I^{(6)}
    \end{pmatrix}\succeq 0.
\end{equation}
The lower-point interactions that enter these statements are $\frac{A^{(2)}}{2^3} \pi^2 \Box^2 \pi^2$,  $\frac{B^{(3)}}{3!\, 2} \pi^3 \Box^3\pi^2$, $\frac{B_A^{(4)}}{3!\, 2} \pi^3 \Box^4\pi^2$ and $\frac{B_B^{(4)}}{8}\pi \( \Box^2\pi^2 \)^2$, with all other relevant terms collected in appendix \ref{appendix eft basis change}. The structure of their $2\times2$ six-point blocks can be directly derived by projecting the amplitude \eqref{eq 6point expanded} onto the basis listed in appendix \ref{appendix eft basis change}. They reduce to the matrices derived in \cite{Kremminger:2026edr} for $C_L^{(6)}=0$, which is necessary for the theory to arise from the scalar UV-completion. In addition, on the EFT parameter subspace generated by \eqref{lagrangian N higgs} they reduce to the projected versions of \eqref{intro bound shift sym basis 1}, \eqref{intro bound shift sym basis 2}. The above inequalities \eqref{intro projected bound 1}, \eqref{intro projected bound 2} are therefore exact bounds on the EFT parameter space that are consistent with \textit{both} UV models. Note, though, that neither this work nor \cite{Kremminger:2026edr} derive a positivity claim of these matrices outside the two regions of EFT parameter space that admit such UV-completions. Their validity for EFTs with simultaneously nonzero five-point couplings and $C^{(6)}_L$ remains conjectural. The fact that the amplitudes calculated in this paper admit such a positivity structure similar to \cite{Kremminger:2026edr} is remarkable, motivating the stated extension. It strongly suggests that a more general model-independent statement exists, in line with the expectation that one should be able to derive interesting novel constraints that go beyond the $2\rightarrow2$ sector of the S-matrix. 

The rest of the paper is structured as follows: Section \ref{section kinematics} discusses the generalised Mandelstam variables in which we encode the six-point kinematics, as well as the Gram constraint in $D=4$. Section \ref{section uv model} introduces the considered UV theory and derives the effective action for the single Goldstone degree of freedom. In section \ref{section evaluate amplitudes} we evaluate the amplitudes for this action, after which we derive positivity statements on its expansion coefficients in section \ref{section derive uv bound}. We then compare these results to bounds from a scalar UV-completion, showing what survives, what does not and suggest our modifications in section \ref{section compare inf opt UV}. We finally match with the EFT and deduce the corresponding higher-point positivity bounds, both in a shift-symmetric basis of derivative interactions (section \ref{section bounds shift sym basis}) and a general EFT basis (section \ref{section bounds inf opt basis}), before concluding in section \ref{section conclusion}.

\section{Kinematics}\label{section kinematics}
The kinematic variables in which we expand the $N$-particle scattering amplitudes are generalisations of the familiar four-point Mandelstam variables
\begin{equation}\label{def mandelstam 4pt}
    s=-(p_1+p_2)^2\hspace{4cm} t=-(p_2+p_3)^2.
\end{equation}
We define the generalised Mandelstam variables 
\begin{equation}\label{def mandelstam 6pt}
    s_i=-(p_1+...+p_{i+1})^2 \quad i=1,..,N-3 \hspace{1.5cm} t_{ij}=-(p_i+...+p_j)^2 \quad 2\leq i<j\leq N-1.
\end{equation}
For six particles, this results in nine distinct Mandelstam variables. However, since any added external momentum should increase the problem's degrees of freedom by three, these variables cannot all be independent in a four-dimensional spacetime. This is indeed the case and is captured by the vanishing of the Gram determinant
\begin{equation}\label{def gram constraint}
    \text{det}
    \begin{pmatrix}
            0        & p_1\cdot p_2 & p_1\cdot p_3 & p_1\cdot p_4 & p_1\cdot p_5\\
        p_1\cdot p_2 &      0       & p_2\cdot p_3 & p_2\cdot p_4 & p_2\cdot p_5\\
        p_1\cdot p_3 & p_2\cdot p_3 &       0      & p_3\cdot p_4 & p_3\cdot p_5\\
        p_1\cdot p_4 & p_2\cdot p_4 & p_3\cdot p_4 &        0     & p_4\cdot p_5\\
        p_1\cdot p_5 & p_2\cdot p_5 & p_3\cdot p_5 & p_4\cdot p_5 &         0   \\
    \end{pmatrix}=0.
\end{equation}
This equation captures the fact that there can be at most four linearly independent vectors in a four-dimensional vector space. It yields an implicit constraint when written in terms of the nine six-particle Mandelstam variables. It is therefore crucial to take this redundancy into account when expanding the six-point function in terms of these variables. For the expansion orders in this paper, the presence of the Gram constraint only affects the independence of quintic polynomials of the generalised Mandelstam variables. For the considered model, the expanded six-particle amplitude involves four quintic polynomials in the nine variables that are linearly independent. However, since \eqref{def gram constraint} relates them they are not physically distinguishable modulo the Gram determinant. For this reason, both appendix \ref{appendix explicit polynomials} and appendix \ref{appendix basis EFT interactions} only include three terms at that tenth order in momenta/derivatives.  Lower order terms in the expansion are not affected since the left side of \eqref{def gram constraint} is itself a quintic polynomial in Mandelstam variables. To relate otherwise independent sixth order polynomials, a linear combination of them would therefore have to combine into the Gram determinant times a linear combination of Mandelstam variables. However, note that all crossing symmetric linear combinations of Mandelstams vanish by momentum conservation. For the crossing-symmetric contact polynomials at the orders considered, the Gram constraint therefore reduces the basis only at degree five. Independence of the regular light-exchange contributions is checked separately after imposing the same constraint. At even higher orders in the derivative expansion one would expect that \eqref{def gram constraint} again relates polynomials that would otherwise be linearly independent. All results presented in this paper are understood modulo the Gram constraint \eqref{def gram constraint}.

\section{UV Model and Goldstone EFT}\label{section uv model}
\subsection{UV Ansatz}
In order to connect to the positive matrices obtained in \cite{Kremminger:2026edr} the present model should certainly be renormalisable and reduce to a single scalar EFT at low energies. Since one goal of this work was to test whether these bounds hold beyond a purely scalar UV, we also demand that some form of spin exchange happens at high energies. Additionally, it is desired that the theory allows four-, five- and six-point scattering of the light particles, since the bounds in \cite{Kremminger:2026edr} mix these multiplicities. 

Finding a model that retains all of these properties is surprisingly difficult.
For this reason, we start with the following Lagrangian based on the abelian Higgs-Kibble model. It supplies both massive vector particles and scalar-vector interactions in a manifestly renormalisable field theory.
\begin{equation}\label{lagrangian N higgs}
    \mathcal{L}=\sum_a-\frac{1}{4}F_{\mu \nu}^a F^{a\,\mu\nu}-\sum_i (D_\mu\phi_i)^\dagger D^\mu \phi_i - \sum_{ij} \lambda_{ij} \(\phi_i^\dagger \phi_i -\frac{v_i^2}{2}\)\(\phi_j^\dagger \phi_j -\frac{v_j^2}{2}\),
\end{equation}
involving $N$ $U(1)$ gauge fields $\mathcal{A}_\mu^a$ and $N+1$ complex scalars $\phi_i$. The scalar indices $i,\,j$ run from 1 to $N+1$, while the gauge indices $a$ take values from 1 to $N$. We assume throughout that all $v_i$ are nonzero and that the symmetric coupling matrix $\lambda_{ij}$ is positive definite, ensuring a strictly positive mass spectrum for the radial excitations.

While we will move towards a situation where the scalars are generically charged under the different gauge fields, let us start by making the specific ansatz 
\begin{equation}\label{eq covar deriv chain}
    D_\mu \phi_i= \(\partial_\mu +i\, g_{i-1} \mathcal{A}_\mu^{i-1}-i\, g_i \mathcal{A}_\mu^i \) \phi_i.
\end{equation}
This corresponds to the assumption that only the fields $\phi_i$ and $\phi_{i+1}$ are charged under $\mathcal{A}_\mu^i$, with their charges being $-1$ and $1$ respectively. We further assume that all gauge couplings are nonzero. As section \ref{section generic coupling} shows, this model is sufficient to derive the full effective action for the resulting Goldstone field $\pi$, as long as the charge matrix in \eqref{eq generic covar deriv} has full rank. These assumptions ensure that the spectrum contains precisely one massless degree of freedom.

\subsection{Expanding around the Vacuum}
In order to find the particle spectrum of \eqref{lagrangian N higgs}, we need to expand around the physical vacuum. We parameterise  
\begin{equation}
    \phi_i=\frac{1}{\sqrt{2}}\(v_i + \rho_i\) e^{i \, \theta_i}
\end{equation}
with gauge transformations taking the form
\begin{equation}
    \mathcal{A}^i_\mu\rightarrow \mathcal{A}^i_\mu -\frac{1}{g_i}\partial_\mu \alpha_i \qquad \qquad \theta_i\rightarrow \theta_i+\alpha_{i-1}-\alpha_i.
\end{equation}
Since we are working with $N$ gauge fields and $N+1$ scalars, we have 
\begin{equation}
    g_0 \mathcal{A}_\mu^0= g_{N+1} \mathcal{A}_\mu^{N+1}=0, \qquad \qquad \alpha_0=\alpha_{N+1}=0.
\end{equation}
In order to interpret the field content of this model, let us go to unitary gauge, where only the single global Goldstone survives
\begin{equation}\label{eq unitary gauge condition}
    \theta_i \rightarrow \frac{f_\pi}{v_i^2} \pi
\end{equation}
with the normalisation constant $f_\pi$ defined as
\begin{equation}
    \frac{1}{f_\pi^2}=\sum_j \frac{1}{v_j^2}.
\end{equation} 
The symmetric combination of phase factors remains gauge invariant and is denoted by $\pi$ 
\begin{equation}\label{eq definition Goldstone}
    \pi= f_\pi\sum_j \theta_j.
\end{equation}

Let us expand the Lagrangian \eqref{lagrangian N higgs} in this gauge. Its quadratic part evaluates to 
\begin{eqnarray}
   \mathcal{L}_\text{quad}&=&\sum_a -\frac{1}{4} F_{\mu \nu}^a F^{a \, \mu\nu} - \sum_i \frac{1}{2}\partial_\mu \rho_i \partial^\mu \rho_i- \sum_i \frac{v_i^2}{2} \(\frac{f_\pi}{v_i^2} \partial_\mu \pi+g_{i-1} \mathcal{A}_\mu ^{i-1}- g_i \mathcal{A}_\mu^i\)^2\nn \\
    && - \sum_{ij} v_i \lambda_{ij} v_j  \rho_i \rho_j = \sum_a -\frac{1}{4} F_{\mu \nu}^a F^{a \, \mu\nu} - \sum_i \frac{v_i^2}{2}\(g_{i-1} \mathcal{A}_\mu ^{i-1}- g_i \mathcal{A}_\mu^i\)^2 \nn \\
    &&- \frac{1}{2} \partial_\mu \pi \partial^\mu \pi  - \sum_i \frac{1}{2} \partial_\mu \rho_i \partial^\mu \rho_i - \sum_{ij} v_i \lambda_{ij} v_j  \rho_i \rho_j
\end{eqnarray}
In order to read the associated particle spectrum off, we must diagonalise the mass matrices of both the scalar and vector sectors. This defines the diagonalised fields $A^a_\mu$ and $\chi_i$ by writing
\begin{eqnarray}
    \rho_i=R_{ij} \chi_j \qquad &\text{such that}& \qquad \sum_{ij} v_i \lambda_{ij} v_j \rho_i \rho_j= \sum_i \frac{m_i^2}{2} \chi_i^2,\nn\\
    \mathcal{A}^a_\mu=S_{ab} \, A_\mu^b \qquad &\text{such that}& \qquad \sum_i \frac{v_i^2}{2} \(g_{i-1} \mathcal{A}_\mu^{i-1}-g_i \mathcal{A}_\mu^i\)^2=\sum_a \frac{M_a^2}{2} A_\mu^a A^{a \, \mu}.
\end{eqnarray}
In this diagonalised basis, the interaction terms in \eqref{lagrangian N higgs} become
\begin{eqnarray}
    \sum_{ij} \frac{1}{4} \lambda_{ij}\(\rho_i^2 \rho_j^2+ 2 (v_i \rho_j +v_j \rho_i) \rho_i \rho_j\)= \sum_{ijk} \frac{c_{ijk}}{3!} \chi_i \chi_j \chi_k + \sum_{ijkl} \frac{c_{ijkl}}{4!} \chi_i \chi_j \chi_k \chi_l
\end{eqnarray}

\begin{eqnarray}
   &&\sum_i \(\frac{1}{2}\rho_i^2 + v_i \rho_i\)\(\frac{f_\pi}{v_i^2} \partial_\mu \pi+g_{i-1} \mathcal{A}_\mu ^{i-1}- g_i \mathcal{A}_\mu^i\)^2= \sum_i \frac{c_i}{2} \; \chi_i \(\partial_\mu \pi\)^2 \nn \\
   && + \sum_{ij} \frac{c_{ij}}{4} \; \chi_i \chi_j \(\partial_\mu \pi\)^2 + \sum_{ai} k_{ai}\; \chi_i A_\mu^a \,\partial^\mu \pi + \sum_{aij} \frac{k_{aij}}{2}\; \chi_i \chi_j  A_\mu^a \,\partial^\mu \pi \\
   && + \sum_{abi} \frac{h_{abi}}{2} \; \chi_i A_\mu^a A^{b \, \mu} + \sum_{abij} \frac{h_{abij}}{4} \; \chi_i \chi_j A_\mu^a A^{b \, \mu}.\nn
\end{eqnarray}
The newly introduced coupling constants are related to interactions in the undiagonalised basis via
\begin{eqnarray}
    &&\frac{c_{ijk}}{3!}= \sum_{mn} v_m \lambda_{mn} R_{mi} R_{nj} R_{nk} \hspace{2.5cm} \frac{c_{ijkl}}{4!}= \sum_{mn} \frac{1}{4} \lambda_{mn} R_{mi} R_{mj} R_{nk} R_{nl}\nn \\
    && \frac{c_i}{2}= \sum_m \frac{f_\pi^2}{v_m^3}  R_{mi} \hspace{5cm} \frac{c_{ij}}{4}= \sum_m \frac{1}{2} \frac{f_\pi^2}{v_m^4} R_{mi} R_{mj} \nn \\
    &&k_{ai}=2 \sum_{m} \frac{f_\pi}{v_m} R_{mi} (g_{m-1} S_{m-1\,a} -g_m S_{ma}) \hspace{1cm } \frac{k_{aij}}{2}= \sum_{m} \frac{f_\pi}{v_m^2} R_{mi} R_{mj} (g_{m-1} S_{m-1\,a} -g_m S_{ma})\nn \\
    && \frac{h_{abi}}{2}=\sum_m v_m R_{mi} (g_{m-1} S_{m-1 \, a}-g_m S_{ma})(g_{m-1} S_{m-1 \, b}-g_m S_{mb}) \\
    && \frac{h_{abij}}{4}=\frac{1}{2}\sum_{m} R_{mi} R_{mj} (g_{m-1} S_{m-1 \, a}-g_m S_{ma})(g_{m-1} S_{m-1 \, b}-g_m S_{mb}).\nn
\end{eqnarray}
Symmetrisation over the scalar and vector indices separately is understood in the above expressions. Combining everything, we arrive at the diagonalised Lagrangian 
\begin{eqnarray}\label{Lagrangian diagonalised}
    \mathcal{L}&=& \sum_a -\frac{1}{4} F_{\mu\nu}^a F^{a \, \mu\nu} -\sum_a \frac{M_a^2}{2} A_\mu^a A^{a \, \mu}
    - \frac{1}{2}\partial_\mu \pi \partial^\mu \pi - \sum_i \frac{1}{2} \partial_\mu \chi_i \partial^\mu \chi_i -\sum_i \frac{m_i^2}{2} \chi_i^2\nn \\
    &&- \sum_{ijk} \frac{c_{ijk}}{3!} \chi_i \chi_j \chi_k - \sum_{ijkl} \frac{c_{ijkl}}{4!} \chi_i \chi_j \chi_k \chi_l- \sum_i \frac{c_i}{2} \; \chi_i \(\partial_\mu \pi\)^2 - \sum_{ij} \frac{c_{ij}}{4} \; \chi_i \chi_j \(\partial_\mu \pi\)^2 \\
    &&- \sum_{ai} k_{ai}\; \chi_i A_\mu^a \,\partial^\mu \pi - \sum_{aij} \frac{k_{aij}}{2}\; \chi_i \chi_j  A_\mu^a \,\partial^\mu \pi - \sum_{abi} \frac{h_{abi}}{2} \; \chi_i A_\mu^a A^{b \, \mu} - \sum_{abij} \frac{h_{abij}}{4} \; \chi_i \chi_j A_\mu^a A^{b \, \mu}.\nn 
\end{eqnarray}
It involves $N$ massive vector fields $A^a_\mu$, $N+1$ massive real scalars $\chi_i$ and a single remaining Goldstone boson $\pi$.

\subsection{Deriving the Effective Action}
Starting from Lagrangian \eqref{Lagrangian diagonalised}, we obtain an effective action for the Goldstone field $\pi$ by integrating out all massive degrees of freedom in the theory. To obtain the tree-level effective action we solve the heavy fields' equations of motion in terms of $\pi$. The resulting Lagrangian should be a valid model capturing the dynamics of $\pi$ in the regime where loop effects can be neglected.
\begin{eqnarray}
    &&\Delta_i^{-1} \chi_i \equiv \(\Box-m_i^2\) \chi_i =\frac{c_i}{2} \partial_\mu \pi \partial^\mu \pi +\sum_j \frac{c_{ij}}{2} \chi_j \partial_\mu \pi \partial^\mu \pi + \sum_{jk} \frac{c_{ijk}}{2}\chi_j \chi_k +  \sum_a k_{ai} A_\mu^a \partial^\mu \pi  + \mathcal{O}(\pi^5)\nn \\
    &&\qquad = \frac{c_i}{2} \partial_\mu \pi \partial^\mu \pi+\sum_j \frac{c_{ij} c_j}{4}\partial_\mu \pi \partial^\mu \pi \, \Delta_j \, \partial_\nu \pi \partial^\nu \pi + \sum_{jk} \frac{c_{ijk} c_j c_k}{8} \(\Delta_j \, \partial_\mu \pi \partial^\mu \pi\) \(\Delta_k \, \partial_\nu \pi \partial^\nu \pi\) \nn \\
    &&\qquad + \sum_{aj} \frac{k_{ai} k_{aj} c_j}{2}\partial^\mu \pi \, D^{(a)}_{\mu\nu}\( \partial^\nu \pi \, \Delta_j \, \partial_\rho \pi \partial^\rho \pi\) +\mathcal{O}(\pi^6)\\
    &&\(D_{\mu\nu}^{(a)}\)^{-1} A^{a \, \nu} \equiv \((\Box-M_a^2) \,\eta_{\mu\nu}- \partial_\mu \partial_\nu\)A^{a \, \nu} =\sum_i k_{ai} \, \chi_i \partial_\mu \pi +\mathcal{O}(\pi^5)\nn\\
    &&\qquad = \sum_i \frac{k_{ai}c_i}{2} \partial_\mu \pi \, \Delta_i \, \partial_\nu \pi \partial^\nu \pi + \mathcal{O}(\pi^5)
\end{eqnarray}
The effective action that we obtain is
\begin{eqnarray}\label{lagrangian effective action}
    \mathcal{L}&=&-\frac{1}{2} \partial_\mu \pi \partial^\mu \pi -\sum_i \frac{c_i^2}{8} \partial_\mu \pi \partial^\mu \pi \(\Delta_i \, \partial_\nu \pi \partial^\nu \pi\) -\sum_{ij} \frac{c_i c_{ij} c_j}{16} \partial_\mu \pi \partial^\mu \pi \(\Delta_i\, \partial_\nu \pi \partial^\nu \pi \) \(\Delta_j \, \partial_\rho \pi \partial^\rho \pi \) \nn\\ 
    &&- \sum_{ijk} \frac{c_{ijk} c_i c_j c_k}{3!\, 2^3} \(\Delta_i \, \partial_\mu \pi \partial^\mu \pi\) \(\Delta_j \, \partial_\nu \pi \partial^\nu \pi\) \(\Delta_k \, \partial_\rho \pi \partial^\rho \pi\)\\
    &&- \sum_{aij} \frac{k_{ai} k_{aj} c_i c_j}{8} \partial^\mu \pi \(\Delta_i \, \partial_\alpha\pi \partial^\alpha \pi\) D_{\mu \nu}^{(a)} \( \,\partial^\nu \pi \(\Delta_j \, \partial_\rho \pi \partial^\rho \pi\)\)+\mathcal{O}(\pi^8)\nn.
\end{eqnarray}
Comparing this action with our wish list, stated at the beginning of this section, we see that some, but not all of our desired properties are  fulfilled. The model we started with provides a renormalisable tree-level UV completion of the Goldstone EFT, admitting a single light degree of freedom. Additionally, it includes effective six-particle interactions mediated by a spin-1 field, as captured by the last term in the effective action above. Note that the original Lagrangian \eqref{lagrangian N higgs} has an additional discrete symmetry
\begin{equation}
    \phi_i\rightarrow\phi_i^\dagger \hspace{2cm} A_\mu^a\rightarrow-A_\mu^a.
\end{equation}
This makes the effective action invariant under $\pi \rightarrow-\pi$. The five $\pi$ amplitude therefore vanishes for the considered model.

Let us briefly comment on the similarity of the Lagrangian \eqref{lagrangian effective action} to the effective action in \cite{Kremminger:2026edr}, where the considered UV-Ansatz was a generic $N$ scalar model. In both cases, there is a single four-point interaction mediated by heavy exchanges. The associated coupling constant is manifestly positive. At six points, the sign of the interaction mediated by three heavy scalars is not manifest in this parametrisation. A manifestly positive coupling also emerges. In the present model, the latter receives contributions from spin-1 exchange.

\subsection{A Comment on Generic Coupling}\label{section generic coupling}
Having derived the effective action that arises from the specific coupling structure \eqref{eq covar deriv chain}, let us move on to a more general setting. In particular, let us consider the case where each scalar is charged arbitrarily under any of the gauge fields. The covariant derivative in Lagrangian \eqref{lagrangian N higgs} then takes the form
\begin{equation}\label{eq generic covar deriv}
    D_\mu\phi_i=\partial_\mu \phi_i+i\sum_a q_{ia} g_a \mathcal{A}_\mu^a \phi_i,
\end{equation}
with $q_{ia}$ the charge of scalar $\phi_i$ under $\mathcal{A}_\mu^a$. Under a general gauge transformation,
\begin{equation}
    \mathcal{A}_\mu^a\rightarrow \mathcal{A}_\mu^a-\frac{1}{g_a}\partial_\mu \alpha^a \qquad \qquad \theta_i\rightarrow \theta_i+\sum_a q_{ia} \alpha_a.
\end{equation}
Since we start out with $N+1$ scalars and $N$ gauge fields, the charge matrix $q_{ia}$ will have dimensions $N+1 \times N$ and, by assumption, has rank $N$. Consequently, its left null space is one-dimensional and spanned by a vector $\vec{n}$, unique up to normalisation, satisfying
\begin{equation}
    \sum_i n_i q_{ia}=0 \qquad \forall a=1,...,N.
\end{equation}
We conclude that the specific combination $\sum_i n_i \theta_i$ is gauge invariant. Going to unitary gauge, we have 
\begin{equation}
    \phi_i=\frac{1}{\sqrt{2}}\(v_i+\rho_i\)\, \exp{\(i \, \frac{f_\pi n_i}{v_i^2} \pi\)}\, .
\end{equation}
Here we have again introduced the single normalised Goldstone field 
\begin{equation}
    \pi= f_\pi \sum_i n_i \theta_i \qquad \qquad \frac{1}{f_\pi^2}=\sum_i \frac{n_i^2}{v_i^2}
\end{equation}
Written in this gauge, the quadratic sector in Lagrangian \eqref{lagrangian N higgs} becomes
\begin{eqnarray}
    \mathcal{L}_{\text{quad}}&=&\sum_a -\frac{1}{4}F_{\mu\nu}^a F^{a\, \mu\nu}-\sum_i\frac{1}{2} \partial_\mu\rho_i\partial^\mu\rho_i-\sum_i \frac{v_i^2}{2} \(\frac{f_\pi n_i}{v_i^2}\partial_\mu\pi+\sum_a q_{ia} g_a \mathcal{A}_\mu^a\)^2-\sum_{ij} v_i\lambda_{ij}v_j\rho_i \rho_j\nn\\
    &=&\sum_a -\frac{1}{4}F_{\mu\nu}^a F^{a\, \mu\nu}-\sum_{abi} \frac{v_i^2 \,q_{ia} g_a \, q_{ib} g_b}{2}\mathcal{A}_\mu^a\mathcal{A}^{b\, \mu}
    -\sum_i\frac{1}{2} \partial_\mu\rho_i\partial^\mu\rho_i -\sum_{ij} v_i\lambda_{ij}v_j\rho_i \rho_j-\frac{1}{2} \partial_\mu \pi \partial^\mu\pi.\nn\\
\end{eqnarray}
As was the case in the prior discussion, we introduce rotation matrices that diagonalise $\mathcal{L}_\text{quad}$. We see that a more general coupling structure induces a less diagonal $\mathcal{L}_\text{quad}$ and therefore a more involved rotation diagonalising its quadratic gauge sector. However, in the diagonal basis the same effective action arises. Defining rotations
\begin{eqnarray}
    \rho_i=R_{ij} \chi_j \qquad &\text{such that}& \qquad \sum_{ij} v_i \lambda_{ij} v_j \rho_i \rho_j= \sum_i \frac{m_i^2}{2} \chi_i^2,\nn\\
    \mathcal{A}^i_\mu=S_{ij} \, A_\mu^j \qquad &\text{such that}& \qquad \sum_{abi} \frac{v_i^2 \,q_{ia} g_a \, q_{ib} g_b}{2} \mathcal{A}_\mu^a\mathcal{A}^{b\,\mu}=\sum_a \frac{M_a^2}{2} A_\mu^a A^{a \, \mu},
\end{eqnarray}
we see that the action in the diagonalised basis reduces to \eqref{Lagrangian diagonalised}. The only difference lies in the rotational matrices relating the couplings in the different bases and the additional weighting factors $n_i$ that come from the more general unitary gauge condition.

\section{Establishing Bounds}
\subsection{Evaluating Amplitudes}\label{section evaluate amplitudes}
After having established an effective action for the Goldstone in \eqref{lagrangian effective action}, let us evaluate the associated tree-level amplitudes involving up to six particles. The four-point function is given by summing over heavy scalar exchange diagrams for all distinct channels
\begin{eqnarray}\label{eq 4pt expanded}
\mathcal{A}_{4\pi}(s,t)&=&\sum_{\sigma \in S_4} \symfactor{\Gamma}
      \feynpdf[120pt]{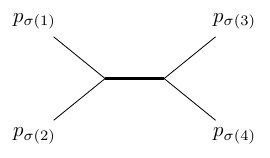}\nn \\
         &=& \sum_i \frac{c_i^2}{4} \(\frac{s^2}{-s+m_i^2}+\frac{t^2}{-t+m_i^2}+\frac{(s+t)^2}{s+t+m_i^2}\)\\
         &=&\sum_i \frac{c_i^2}{2m_i^2} (s^2+st+t^2)- \sum_i \frac{3 c_i^2}{4m_i^4} s t (s+t)+ \mathcal{O}(s,t)^4.\nn
\end{eqnarray}
We represent the heavy scalar mediator by a thick line and denote the symmetry factor associated to the graph by $\symfactor{\Gamma}$, avoiding double counting distinct permutations that encode identical channels. The factor of $4$ arises here from translating the inner products of momenta into squares $(p+q)^2=2 \, p_\mu q^\mu$ for massless on-shell momenta. Since there is no cubic vertex in \eqref{lagrangian effective action}, no interactions mediated by the Goldstone contribute to $\mathcal{A}_{4\pi}$. 

The six-point function gets contributions from three distinct interactions mediated by heavy particles only, as well as one that includes internal Goldstones. The generalised Mandelstam variables that encode the kinematics are defined in Eq. \ref{def mandelstam 6pt}. Starting with the only topology that involves massless propagators,
\begin{eqnarray}\label{diagram 1 light pole example}
    \feynpdf[150pt]{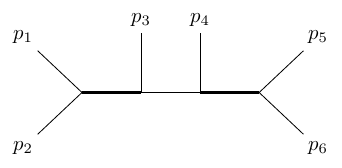}=\sum_{ij} \frac{c_i^2 c_j^2}{16} \frac{s_1 s_3 \(s_2-s_1\) \(s_2-s_3\)}{\(-s_2\) \(-s_1+m_i^2\)\(-s_3+m_j^2\)}.
\end{eqnarray}
Since this channel involves a massless pole which remains after expanding in heavy masses, we need to establish a prescription to split the contributions into a part that is analytic in $s_2$ and a pole piece. This split is implemented by writing 
\begin{equation}\label{eq example pole spliting}
    \frac{\mathcal{F}(s_1,s_2,s_3)}{\(-s_2\)}=\frac{\mathcal{F}(s_1,s_2,s_3)-\mathcal{F}(s_1,0,s_3)}{\(-s_2\)}+\frac{\mathcal{F}(s_1,0,s_3)}{\(-s_2\)},
\end{equation}
where $\mathcal{F}$ represents the numerator in \eqref{diagram 1 light pole example}, as well as the massive propagators. The other Mandelstam variables are held fixed. The first term is then fully analytic in $s_2$, as can easily be seen by Taylor expanding the numerator. However, if the light pole depends on multiple Mandelstam variables, the choice of variable in which to resolve the pole is ambiguous. Keeping the same prescription used in \cite{Kremminger:2026edr}, we extract analytic contributions from light exchanges by resolving poles in terms of momenta triplets: If the ambiguous light propagator involves $s_2=-(p_1+p_2+p_3)^2$, we subtract the residue with respect to $s_2$. If no $s_2$ is present, we resolve the pole with respect to $t_{24}=-(p_2+p_3+p_4)^2$. For light propagators that include neither of those variables, we interpret it as a pole in $t_{35}=-(p_3+p_4+p_5)^2$. Since any propagator depending on multiple Mandelstams involves at least one of these three variables, this prescription allows us to resolve any ambiguity arising from light exchanges. We perform this subtraction before imposing the four-dimensional Gram constraint and subsequently expand the regular remainder at low momentum.

Let us focus on the analytic contributions that arise by separating the pole pieces in this way. For the considered momentum wiring, it is given by
\begin{eqnarray}\label{diagram 2 light pole example}
    \feynpdf[150pt]{6point_light_exchange_example}=\sum_{ij} \frac{c_i^2 c_j^2}{16} \frac{s_1 s_3 \(s_1+s_3-s_2\) }{\(-s_1+m_i^2\)\(-s_3+m_j^2\)}+[\,\text{pole}\,].
\end{eqnarray}

For the purely heavy-exchange diagrams no splitting is necessary. The relevant diagram topologies are
\begin{eqnarray}
    \feynpdf[150pt]{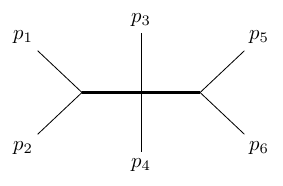}
    &=&-\sum_{ij} \frac{c_i c_{ij} c_j}{8}\frac{s_1 \, s_3 \,  t_{34}}{\(-s_1 +m_i^2\)\(-s_3+m_j^2\)},
\end{eqnarray}

\begin{eqnarray}
    \feynpdf[150pt]{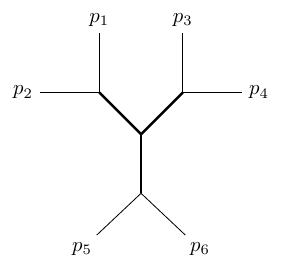}
    &=& \sum_{ijk} \frac{c_{ijk} c_i c_j c_k}{8} \frac{s_1 \, s_3 \,  t_{34}}{\(-s_1 +m_i^2\)\(-t_{34}+m_j^2\)\(-s_3 + m_k^2\)},
\end{eqnarray}

\begin{equation}
    \feynpdf[150pt]{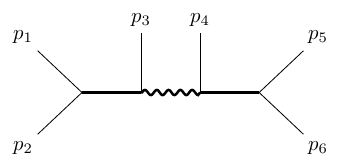}=\sum_{aij} \frac{k_{ai} k_{aj} c_i c_j}{8} \frac{s_1 s_3 \( t_{34} + \frac{1}{2M_a^2} (s_2-s_1)(s_2-s_3) \)}{\(-s_1+m_i^2\)\(-s_2+M_a^2\)\(-s_3+m_j^2\)}.
\end{equation}

To obtain the full six-point amplitude we sum over exchange channels and expand in the regime where all masses are heavy. Accounting for the presence of the Gram constraint in $D=4$, the result is 
\begin{eqnarray}\label{eq 6point expanded}
    \mathcal{A}_{6\pi}&=&
    \sum_{\sigma \in S_6} \Biggl(\symfactor{\Gamma_1}
        \feynpdf[140pt]{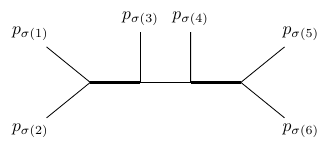}+ 
    \symfactor{\Gamma_2}  
    \feynpdf[140pt]{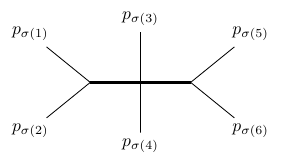}
    \nn \\
    &&+ \symfactor{\Gamma_3}
    \feynpdf[140pt]{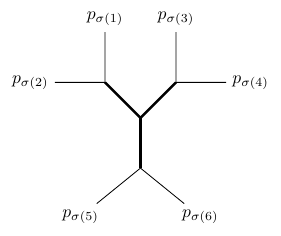} 
    +\symfactor{\Gamma_1}
    \feynpdf[140pt]{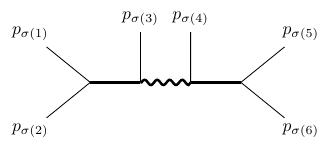} \Biggr)\nn \\
    &=& \gamma^{(3)} p^{(3)}+ \gamma_l^{(3)} p_l^{(3)} +  \gamma^{(4)}_A p_A^{(4)} + \gamma^{(4)}_B p_B^{(4)}+\gamma_l^{(4)} p_l^{(4)}+ \gamma^{(5)}_A p_A^{(5)}+ \gamma^{(5)}_B p_B^{(5)}+ \gamma^{(5)}_C p_C^{(5)} \\
    &&+\gamma^{(5)}_{l \, A} p_{l \, A}^{(5)} +  \gamma^{(5)}_{l \, B} p_{l \, B}^{(5)} + \gamma^{(6)}_A p_A^{(6)}+ \gamma^{(6)}_B p_B^{(6)}+ \gamma^{(6)}_C p_C^{(6)}+ \gamma^{(6)}_D p_D^{(6)}+\gamma^{(6)}_E p_E^{(6)}+\gamma^{(6)}_F p_F^{(6)}\nn\\
    &&+\gamma^{(6)}_G p_G^{(6)} +\gamma^{(6)}_{l \, A} p_{l \, A}^{(6)} +  \gamma^{(6)}_{l \, B} p_{l \, B}^{(6)}+[\, \text{poles} \,] +\mathcal{O}(s_i,t_{ij})^7\nn
\end{eqnarray}
One of the advantages of the introduced pole prescription is that all analytic contributions extracted from light-exchange diagrams are linearly independent from the sector only involving heavy internal propagators. We label contributions coming from the light pole prescription by an additional $l$ label. 

There is an inherent ambiguity in choosing the different polynomials $p^{(n)}_I$, in which the result of \eqref{eq 6point expanded} is presented. While it is important to choose a minimal set of polynomials in which to expand the amplitude contributions at each order, any set that spans the same linear combinations is valid. This means that the number of polynomials presented above is fixed separately for each order.  Choosing a set of polynomials at each order is analogous to a basis choice of derivative interactions, generated by the UV-complete Lagrangian \eqref{lagrangian N higgs}. The specific set above was chosen in order to manifest positivity of the associated Wilson coefficients and to connect to a EFT basis that manifests shift symmetry, i.e. has derivatives acting on each field. 

To isolate positivity bounds that do not rely on the specific form of the scalar potential, we focus on those expansion coefficients that receive no contribution from the topology $\Gamma_3$, mediated by three heavy scalars. We state the corresponding terms at each order below. The full list of polynomials can be seen in appendix \ref{appendix explicit polynomials} with their associated expansion coefficients in \ref{appendix explicit coefficients}. 

\begin{eqnarray}\label{eq list of coefficients and polynomials}
    p^{(4)}_B&=& \frac{1}{8}\sum_{\sigma \in S_6} \(-(p_i+p_j)^2\)\(-(p_i+p_k)^2\) \(-(p_l+p_m)^2\) \(-(p_l+p_n)^2\) \nn \\
    p^{(5)}_C&=& \frac{1}{12} \sum_{\sigma \in S_6} \(-(p_i+p_j)^2\) \(-(p_i+p_k)^2\)\(-(p_l+p_m)^2\)\(-(p_m+p_n)^2\)\(-(p_n+p_l)^2\) \nn \\
    p^{(6)}_D&=& \frac{1}{12} \sum_{\sigma \in S_6} \(-(p_i+p_j)^2\)^3 \(-(p_k+p_l)^2\)\(-(p_k+p_m)^2\)\(-(p_k+p_n)^2\) \nn\\
    p^{(6)}_E&=& \frac{1}{4} \sum_{\sigma \in S_6} \(-(p_i+p_j)^2\)^2 \(-(p_k+p_l)^2\)^2 \(-(p_k+p_m)^2\)\(-(p_l+p_n)^2\) \nn \\
    p^{(6)}_F&=& \frac{1}{2} \sum_{\sigma \in S_6} \(-(p_i+p_j)^2\)^2 \(-(p_i+p_k)^2\) \(-(p_l+p_m)^2\)^2 \(-(p_l+p_n)^2\) \\
    p^{(6)}_G&=& \frac{1}{4} \sum_{\sigma \in S_6} \(-(p_i+p_j)^2\)\(-(p_j+p_k)^2\)\(-(p_k+p_l)^2\) \(-(p_l+p_i)^2\) \(-(p_i+p_m)^2\) \(-(p_k+p_n)^2\) \nn\\
    \gamma_B^{(4)}&=& \frac{1}{4}\sum_{aij}\frac{k_{ai} k_{aj} c_i c_j}{M_a^4 m_i^2 m_j^2}  
    \hspace{2cm} \gamma_C^{(5)} =-\frac{1}{8}\sum_{aij} \frac{k_{ai}k_{aj}c_i c_j}{M_a^6 m_i^2 m_j^4}(9 M_a^2+4 m_j^2) \nn\\
    \gamma_D^{(6)}&=&-\frac{1}{32} \sum_{aij} \frac{k_{ai}k_{aj} c_i c_j}{M_a^8 m_i^2 m_j^6}(12 M_a^4 +4M_a^2 m_j^2 +3 m_j^4) \hspace{2cm}\gamma_G^{(6)}=\frac{3}{16} \sum_{aij}\frac{k_{ai} k_{aj} c_i c_j}{M_a^8 m_i^2 m_j^2} \nn\\ 
    \gamma_E^{(6)}&=&\frac{1}{64} \sum_{aij} \frac{k_{ai}k_{aj} c_i c_j}{M_a^8 m_i^2 m_j^4}(8M_a^2 +9 m_j^2) \hspace{2cm} \gamma_F^{(6)}=\frac{1}{16} \sum_{aij} \frac{k_{ai}k_{aj} c_i c_j}{M_a^8 m_i^4 m_j^4}(M_a^4 +2 M_a^2 m_i^2 +m_i^2 m_j^2)
    \qquad\nn
\end{eqnarray}
The prefactors are chosen here to avoid double counting distinct permutations that yield the same monomial. The sums should be understood as 
$${\sum_{\sigma \in S_6}f(p_i,p_j,p_k,p_l,p_m,p_n)\equiv \sum_{\sigma \in S_6}f(p_{\sigma(1)},p_{\sigma(2)},p_{\sigma(3)},p_{\sigma(4)},p_{\sigma(5)},p_{\sigma(6)})}.$$

\subsection{Constructing Positive Matrices}\label{section derive uv bound}
From the list of amplitude contributions in \eqref{eq list of coefficients and polynomials} we identify several non-negative coefficients.
\begin{eqnarray}
    && \hspace{4cm} \gamma_B^{(4)}=\frac{1}{4}\sum_a \(\sum_i \frac{k_{ai}c_i}{M_a^2 m_i^2}\)^2\geq 0 \\
    &&\gamma_F^{(6)}=\frac{1}{16}\sum_a \(\sum_i \frac{k_{ai}c_i}{M_a^4 m_i^4} (M_a^2 +m_i^2)\)^2\geq 0
    \qquad \gamma_G^{(6)}=\frac{3}{16}\sum_a \(\sum_i \frac{k_{ai}c_i}{M_a^4 m_i^2}\)^2\geq 0\nn
\end{eqnarray}
Additional non-linear relations can also be stated. For this we also note that the combination 
\begin{equation}
    -45\gamma_E^{(6)}+81\gamma_F^{(6)}+\frac{145}{12}\gamma_G^{(6)}=\sum_a \(\sum_i\frac{k_{ai}c_i}{M_a^4 m_i^4} \(\frac{9}{4} M_a^2+m_i^2\)\)^2
\end{equation}
admits a representation as a square. It can be combined into a non-linear Cauchy-Schwarz inequality, relating six-point Wilson coefficients at different orders in the derivative expansion
\begin{eqnarray}
    &&\gamma_B^{(4)} \(-45\gamma_E^{(6)}+81\gamma_F^{(6)}+\frac{145}{12}\gamma_G^{(6)}\)-\(\gamma_C^{(5)}\)^2\\
    &&=\sum_a \( 
    \frac{1}{2}\sum_i \frac{k_{ai} c_i}{M_a^2 m_i^2}\)^2\cdot\sum_a \(\sum_i\frac{k_{ai}c_i}{M_a^4 m_i^4} \(\frac{9}{4} M_a^2+m_i^2\)\)^2 -\( \frac{1}{2} \sum_{aij} \frac{k_{ai}k_{aj}c_i c_j}{M_a^6 m_i^2 m_j^4} \(\frac{9}{4} M_a^2 +m_j^2\)\)^2 \geq0. \nn
\end{eqnarray}
There is also another relation connecting different coefficients at the same order
\begin{eqnarray}
    && \frac{1}{3}\gamma_G^{(6)} \gamma_F^{(6)}-\(\frac{1}{2}\gamma_E^{(6)}-\frac{1}{24}\gamma_G^{(6)}\)^2\\
    &&=\sum_a \(\frac{1}{4} \sum_i \frac{k_{ai}c_i}{M_a^4 m_i^2}\)^2\cdot \sum_a \(\frac{1}{4} \sum_i\frac{k_{ai}c_i}{M_a^4 m_i^4}(M_a^2+m_i^2)\)^2-\(\frac{1}{16}\sum_{aij} \frac{k_{ai} k_{aj} c_i c_j}{M_a^8 m_i^2m_j^4}(M_a^2+m_j^2)\)^2\geq0.\nn
\end{eqnarray}
These statements can be collected by imposing the positive semi-definiteness on the following Gram matrices
\begin{equation}\label{eq positive matrices new basis}
    \begin{pmatrix}
        \gamma_B^{(4)} & \gamma_C^{(5)}\\
        \gamma_C^{(5)} & \;-45\gamma_E^{(6)}+81\gamma_F^{(6)}+\frac{145}{12}\gamma_G^{(6)}
    \end{pmatrix} \succeq 0, \hspace{1.5cm}
    \begin{pmatrix}
       \frac{1}{3} \gamma_G^{(6)} & \frac{1}{2}\gamma_E^{(6)}-\frac{1}{24}\gamma_G^{(6)}\\
        \frac{1}{2}\gamma_E^{(6)}-\frac{1}{24}\gamma_G^{(6)} & \gamma_F^{(6)}
    \end{pmatrix}\succeq 0.
\end{equation}
For a single massive vector, both determinants vanish, since each Gram matrix has rank at most one.

\subsection{Comparison with a Scalar UV}\label{section compare inf opt UV}
One of the main motivations for this work was checking whether the positivity structure observed in \cite{Kremminger:2026edr} gets spoiled by the presence of spin exchange at high energies. While the occurrence of the positive matrices \eqref{eq positive matrices new basis} seems promising, it is interesting to check how these bounds compare to the ones obtained in prior work. For this, let us write the above amplitude in terms of the polynomials encoded by the basis of derivative interactions given in appendix D of \cite{Kremminger:2026edr}. It includes more derivative interactions than the EFT considered here, with the additional terms not respecting the scalar's shift symmetry. We list the derivative interactions, as well as their momentum space representation in appendix \ref{appendix eft basis change}. We denote the light polynomials of order $n$ that arise in this basis by $P_l^{(n)}$. The explicit basis transformation is given by
\begin{equation}
    \gamma_A^{(4)} p_A^{(4)}+\gamma_B^{(4)} p_B^{(4)}+ \gamma_l^{(4)} p_l^{(4)} = \Gamma_A^{(4)} P_A^{(4)} + \Gamma_B^{(4)} P_B^{(4)} + \Gamma_C^{(4)} P_C^{(4)} + \Gamma_D^{(4)} P_D^{(4)}+ \gamma_l^{(4)} P_l^{(4)}
\end{equation}
\begin{eqnarray}
    &\Gamma_A^{(4)}=\(\frac{1}{2}\gamma_A^{(4)}+ 2 \gamma_l^{(4)}\) \qquad \Gamma_B^{(4)}=\( \gamma_A^{(4)}+\frac{1}{2} \gamma_B^{(4)}+4 \gamma_l^{(4)}\) \qquad \Gamma_C^{(4)}=\(-\frac{1}{2}\gamma_A^{(4)}-\frac{1}{4}\gamma_B^{(4)}- \gamma_l^{(4)}\) &\nn\\
    & \Gamma_D^{(4)}=\frac{1}{4} \gamma_B^{(4)}&
\end{eqnarray}
\begin{eqnarray}
    &&\gamma^{(5)}_A p_A^{(5)}+ \gamma^{(5)}_B p_B^{(5)}+ \gamma^{(5)}_C p_C^{(5)} +\gamma^{(5)}_{l \, A} p_{l \, A}^{(5)}+  \gamma^{(5)}_{l \, B} p_{l \, B}^{(5)}=\Gamma_A^{(5)} P_A^{(5)} + \Gamma_B^{(5)} P_B^{(5)} +\Gamma_C^{(5)} P_C^{(5)}
    \nn\\
    &&\hspace{2cm}+ \Gamma_D^{(5)} P_D^{(5)} + \Gamma_E^{(5)} P_E^{(5)} + \gamma_{l\,A}^{(5)} P_{l\,A}^{(5)}+ \gamma_{l\,B}^{(5)} P_{l\,B}^{(5)}
\end{eqnarray}
\begin{eqnarray}
    &\Gamma_A^{(5)}=\(\frac{1}{2} \gamma_B^{(5)}-\frac{2}{15}\gamma_C^{(5)}+\gamma_{l\, A}^{(5)}\) \qquad 
    \Gamma_B^{(5)}=\(\frac{1}{2} \gamma_B^{(5)}-\frac{1}{6} \gamma_C^{(5)}+\gamma_{l\, A}^{(5)}+2 \gamma_{l\, B}^{(5)}\)&\\
    &\Gamma_C^{(5)}=\(\gamma_A^{(5)}+\frac{1}{2} \gamma_C^{(5)}+2 \gamma_{l\, B}^{(5)}\)\qquad 
    \Gamma_D^{(5)}=\(-\frac{1}{2} \gamma_B^{(5)}+\frac{1}{6} \gamma_C^{(5)}-\frac{1}{2}\gamma_{l\, A}^{(5)}\) \qquad \Gamma_E^{(5)}=-\frac{1}{30} \gamma_C^{(5)}&\nn
\end{eqnarray}
\begin{eqnarray}
    &&\gamma^{(6)}_A p_A^{(6)}+ \gamma^{(6)}_B p_B^{(6)}+ \gamma^{(6)}_C p_C^{(6)}+ \gamma^{(6)}_D p_D^{(6)}+\gamma^{(6)}_E p_E^{(6)}+\gamma^{(6)}_F p_F^{(6)}+\gamma^{(6)}_G p_G^{(6)} +\gamma^{(6)}_{l \, A} p_{l \, A}^{(6)} +  \gamma^{(6)}_{l \, B} p_{l \, B}^{(6)}\nn\\
    &&\hspace{2cm} = \Gamma^{(6)}_A P_A^{(6)}+ \Gamma_B^{(6)} P_B^{(6)} + \Gamma_C^{(6)} P_C^{(6)}+ \Gamma_D^{(6)} P_D^{(6)} + \Gamma_E^{(6)} P_E^{(6)} + \Gamma_F^{(6)} P_F^{(6)} +\Gamma_G^{(6)} P_G^{(6)}\nn\\
    &&\hspace{2cm} \quad + \Gamma_H^{(6)} P_H^{(6)}+\Gamma_I^{(6)} P_I^{(6)}+ \Gamma_J^{(6)} P_J^{(6)} +\Gamma_L^{(6)} P_L^{(6)} + \gamma_{l\,A}^{(6)} P_{l\,A}^{(6)}+\gamma_{l\,B}^{(6)} P_{l\, B}^{(6)}
\end{eqnarray}
\begin{eqnarray}\label{UV coefficient inf opt 6th}
    \Gamma^{(6)}_A&=&\(\frac{1}{2} \gamma^{(6)}_A-\frac{1}{3}\gamma_D^{(6)}+\frac{1}{3} \gamma_E^{(6)}-\frac{5}{24}\gamma_G^{(6)}+ 2\gamma_{l \,A}^{(6)}\) \qquad \Gamma_G^{(6)}=\(-\frac{1}{6}\gamma_D^{(6)}+\frac{1}{3}\gamma_E^{(6)}-\frac{1}{9}\gamma_G^{(6)}\)\nn\\
    \Gamma_B^{(6)}&=&\(\frac{1}{2} \gamma^{(6)}_A- \frac{1}{2}\gamma_D^{(6)}+\frac{2}{3}\gamma_E^{(6)}-\gamma_F^{(6)}-\frac{5}{24}\gamma_G^{(6)}+ 2 \gamma_{l \,A}^{(6)}+\gamma_{l \,B}^{(6)}\)\nn\\
    \Gamma_C^{(6)}&=&\(\frac{1}{3} \gamma_D^{(6)}-\frac{2}{3}\gamma_E^{(6)}+\frac{2}{9}\gamma_G^{(6)} +2 \gamma_{l \,B}^{(6)}\) \qquad 
    \Gamma_H^{(6)}=\(-\frac{1}{6} \gamma_E^{(6)}-\frac{1}{24}\gamma_G^{(6)}\)\nn\\
    \Gamma_D^{(6)}&=&\(\gamma^{(6)}_B+\frac{1}{2}\gamma_D^{(6)}-\frac{2}{3} \gamma_E^{(6)}+ \gamma_F^{(6)}+\frac{1}{3} \gamma_G^{(6)}+\gamma_{l \,B}^{(6)}\)\nn\\
    \Gamma_E^{(6)}&=&\(\gamma_C^{(6)}+3 \gamma_E^{(6)}-\frac{3}{4} \gamma_G^{(6)}\) \qquad \Gamma_I^{(6)}=\gamma_F^{(6)} \qquad
    \Gamma_J^{(6)}=\frac{1}{9} \gamma_G^{(6)} \qquad
    \Gamma_L^{(6)}= \gamma_G^{(6)}\nn\\
    \Gamma_F^{(6)}&=&\(-\frac{1}{2} \gamma^{(6)}_A+\frac{1}{2} \gamma_D^{(6)}-\frac{1}{2}\gamma_E^{(6)}+\frac{1}{4}\gamma_G^{(6)}-\gamma_{l \,A}^{(6)}\)
\end{eqnarray}

By writing the amplitude in terms of these polynomials, we can check whether the identities derived in \cite{Kremminger:2026edr} hold. Notice that the polynomial $P^{(6)}_L$ given above was not getting generated by the scalar UV Lagrangian. Let us now check whether the bounds stated in \cite{Kremminger:2026edr} are fulfilled by our current model. Given that they were obtained without the Lagrangian \eqref{lagrangian N higgs} in mind, this would yield evidence that they capture some more general features of six-point scattering. Extracting the relevant expansion coefficients, we obtain the two matrices
\begin{equation}\label{eq UV bounds infinite optimism}
    \begin{pmatrix}
       \alpha^{(2)}&0&0\\
       0& \Gamma_D^{(4)}& \Gamma_E^{(5)}\\
       0&\Gamma_E^{(5)}&\frac{6}{5}\Gamma_H^{(6)}+\frac{9}{25} \Gamma_I^{(6)}+\Gamma_J^{(6)}
    \end{pmatrix}, \qquad \qquad
    \begin{pmatrix}
        \alpha^{(2)}&0&0\\
        0&\Gamma_J^{(6)}& \Gamma_H^{(6)}\\
        0&\Gamma_H^{(6)}&\Gamma_I^{(6)}
    \end{pmatrix},
\end{equation}
with $\alpha^{(2)}=\sum_i \frac{c_i^2}{4m_i^2}$ being the coefficient proportional to $s^2+t^2+u^2$ in \eqref{eq 4pt expanded}. Since the current model does not admit a nonzero five-point amplitude, we focus on the lower $2\times2$ block. Their positivity was based on the observation that the diagonal elements look like sums of squares. The overall positivity then followed by observing that its sub-determinants could be written as exact Cauchy-Schwarz inequalities. It is easy to see that this structure no longer occurs for the two matrices given above. Starting with the left matrix, we can write it as a sum over \textit{two} squares
\begin{eqnarray}\label{eq bound component double square}
     &&\frac{6}{5}\Gamma_H^{(6)}+\frac{9}{25} \Gamma_I^{(6)}+\Gamma_J^{(6)}=-\frac{1}{20}\(4\gamma_E^{(6)}+\gamma_G^{(6)}\)+\frac{9}{25}\gamma_F^{(6)}+\frac{1}{9}\gamma_G^{(6)}\nn\\
     &&=\frac{1}{16}\(-\frac{1}{5} \sum_{aij}\frac{k_{ai}k_{aj}c_i c_j}{M_a^8 m_i^2 m_j^4}(2M_a^2+3 m_j^2)+\sum_a\(\frac{3}{5}\sum_i \frac{k_{ai}c_i}{M_a^4 m_i^4}(M_a^2+m_i^2)\)^2+\frac{1}{3}\sum_a\(\sum_i\frac{k_{ai} c_i}{M_a^4m_i^2}\)^2\)\nn\\
     &&=\frac{1}{16}\sum_a\(\(\frac{3}{5} \sum_i\frac{k_{ai}c_i}{M_a^4 m_i^4}(M_a^2+m_i^2)-\frac{1}{3}\sum_i \frac{k_{ai}c_i}{M_a^4m_i^2}\)^2+\frac{1}{45}\(\sum_i \frac{k_{ai}c_i}{M_a^4m_i^2}\)^2\).
\end{eqnarray}

We therefore find
\begin{eqnarray}
   &&\text{det} \begin{pmatrix}
        \Gamma^{(4)}_D &\Gamma_E^{(5)}\\
        \Gamma_E^{(5)}&\frac{6}{5}\Gamma_H^{(6)}+\frac{9}{25} \Gamma_I^{(6)}+\Gamma_J^{(6)}
    \end{pmatrix}\\
    &&=\sum_a \(\frac{1}{4}\sum_i\frac{k_{ai} c_i}{M_a^2 m_i^2}\)^2\cdot \sum_a \[\(\frac{1}{60}\sum_i\frac{k_{ai}c_i}{M_a^4 m_i^4}(9M_a^2+4m_i^2)\)^2+\frac{1}{720}\(\sum_i \frac{k_{ai}c_i}{M_a^4 m_i^2}\)^2\]\nn\\
    &&-\(\frac{1}{240}\sum_{aij} \frac{k_{ai}k_{aj}c_i c_j}{M_a^6m_i^2m_j^4}(9M_a^2+4m_j^2)\)^2\geq \sum_a \(\frac{1}{4}\sum_i\frac{k_{ai} c_i}{M_a^2m_i^2}\)^2\cdot\frac{1}{720}\sum_a\(\sum_i \frac{k_{ai}c_i}{M_a^4 m_i^2}\)^2\geq 0\nn
\end{eqnarray}

We see that while the bound remains true, it is actually not the tightest possible constraint in this context. Since the first square in \eqref{eq bound component double square} is what is needed for determinant above to resemble a Cauchy-Schwarz inequality, we can try to subtract the second square with the matrix remaining positive. This can be done by adding $-\frac{1}{135} \Gamma_L^{(6)}$, yielding the improved bound 
\begin{equation}\label{improved bound UV scalar basis mixed order}
    \begin{pmatrix}
       \alpha^{(2)}&0&0\\
       0& \Gamma_D^{(4)}& \Gamma_E^{(5)}\\
       0&\Gamma_E^{(5)}&\(\frac{6}{5}\Gamma_H^{(6)}+\frac{9}{25} \Gamma_I^{(6)}+\Gamma_J^{(6)}-\frac{1}{135} \Gamma_L^{(6)}\)
    \end{pmatrix}\succeq 0.
\end{equation}
Since the scalar ansatz in \cite{Kremminger:2026edr} did not yield a nonzero $\Gamma_L^{(6)}$ term in the six-point amplitude, \eqref{improved bound UV scalar basis mixed order} exactly reduces to the original matrix \eqref{eq UV bounds infinite optimism} in the case of a scalar UV theory.

Let us now move to the second matrix in \eqref{eq UV bounds infinite optimism}. It is easy to see that its current form no longer resembles a Cauchy-Schwarz inequality, and indeed its determinant will no longer be positive in general. For a single gauge field, for example, plugging in masses $M=m_1=m,\;m_2=2\,m$ and scalar vacua $(\frac{v_1}{v_2})^4=\frac{32}{5}$ yields for a diagonal scalar potential $\lambda_{12}=0$ a vanishing $\Gamma_I^{(6)}$, while $\Gamma_H^{(6)}$ remains nonzero. This gives a clear counterexample for the proposed bound in its current form.  However, making use of the additional coefficient $\Gamma_L^{(6)}$ we can recover the positivity of an extension of this second matrix. 
\begin{eqnarray}
    &&\Gamma_I^{(6)}\(\Gamma_J^{(6)}-\frac{2}{27}\Gamma_L^{(6)}\)-\(\Gamma_H^{(6)}+\frac{1}{18}\Gamma_L^{(6)}\)^2= \frac{1}{27}\gamma_F^{(6)} \gamma_G^{(6)}-\frac{1}{36}\(\gamma_E^{(6)}-\frac{1}{12}\gamma_G^{(6)}\)^2\\    
    &&=\sum_a \(\frac{1}{4} \sum_i \frac{k_{ai}c_i}{M_a^4m_i^4}(M_a^2+m_i^2)\)^2\cdot \sum_a \(\frac{1}{12} \sum_i \frac{k_{ai}c_i}{M_a^4m_i^2}\)^2-\frac{1}{36}\(\frac{1}{8}\sum_{aij}\frac{k_{ai}k_{aj}c_i c_j}{M_a^8 m_i^2 m_j^4}(M_a^2+m_j^2)\)^2\geq0\nn
\end{eqnarray}
Writing this condition as a matrix, we have
\begin{equation}\label{improved bound UV scalar basis 6th order}
    \begin{pmatrix}
        \alpha^{(2)}&0&0\\
        0&\Gamma_J^{(6)}-\frac{2}{27}\Gamma_L^{(6)}& \Gamma_H^{(6)}+\frac{1}{18}\Gamma_L^{(6)}\\
        0&\Gamma_H^{(6)}+\frac{1}{18}\Gamma_L^{(6)}&\Gamma_I^{(6)}
    \end{pmatrix}\succeq 0,
\end{equation}
which again reduces to the UV statement given in \cite{Kremminger:2026edr} for a scalar theory. To summarise, the two matrix inequalities
\begin{equation}\label{bound UV inf opt basis 1}
     \begin{pmatrix}
       \alpha^{(2)}&\beta^{(3)}&\beta_A^{(4)}+\frac{3}{5} \beta_B^{(4)}\\
       \beta^{(3)}& \Gamma_D^{(4)}& \Gamma_E^{(5)}\\
       \beta_A^{(4)}+\frac{3}{5} \beta_B^{(4)}&\Gamma_E^{(5)}&\(\frac{6}{5}\Gamma_H^{(6)}+\frac{9}{25} \Gamma_I^{(6)}+\Gamma_J^{(6)}-\frac{1}{135} \Gamma_L^{(6)}\)
    \end{pmatrix}\succeq 0,
\end{equation}
\begin{equation}\label{bound UV inf opt basis 2}
    \begin{pmatrix}
        \alpha^{(2)}&\beta_A^{(4)}&\beta_B^{(4)}\\
        \beta_A^{(4)}&\Gamma_J^{(6)}-\frac{2}{27}\Gamma_L^{(6)}& \Gamma_H^{(6)}+\frac{1}{18}\Gamma_L^{(6)}\\
        \beta_B^{(4)}&\Gamma_H^{(6)}+\frac{1}{18}\Gamma_L^{(6)}&\Gamma_I^{(6)}
    \end{pmatrix}\succeq 0,
\end{equation}
capture a common positivity structure of \textit{both} the UV-completion considered in \cite{Kremminger:2026edr} and Lagrangian \eqref{lagrangian N higgs}. We do not claim positivity for amplitudes that do not stem from either of these two classes of theories. It would be interesting to see whether these structures remain positive for more general theories, in particular ones that activate both the term proportional to $\Gamma^{(6)}_L$ while also admitting scattering at five points. This supports the possibility that both cases are manifestations of a general positive feature of UV physics.

\section{Applying Bounds to EFT}\label{section apply bounds}
\subsection{Constraints on Single Goldstone EFT}\label{section bounds shift sym basis}
Having established nonlinear identities among the UV amplitude coefficients in \eqref{eq positive matrices new basis}, let us infer their implications for a single scalar EFT. We want to work in a basis that manifests the shift symmetry of the Goldstone field $\pi \rightarrow \pi + c$ by acting on each field operator with at least one derivative. Additionally, we restrict our analysis to the parity-even sector. Appendix \ref{appendix basis EFT interactions} includes all interactions at four points involving up to fourteen derivatives and six fields with up to twelve derivatives. In order to complete the basis, an additional six-point interaction involving twelve derivatives is needed, which is not generated by the expanded amplitude \eqref{eq 6point expanded}.

Choosing derivative interactions aligned with the polynomial basis in \eqref{eq 6point expanded} allows a straightforward UV-IR matching for EFT contact terms. What must be checked additionally is how the analytic terms arising from the pole subtractions mix in, since the derivative interactions are equivalent only on-shell” to the polynomials listed in \ref{appendix explicit polynomials}. However, the contributions arising through exchange diagrams differ by a local crossing symmetric contribution. We write the tree-level six-point amplitude expanded to sixth order in Mandelstam variables as
\begin{eqnarray}\label{eq 6pt expanded eft}
    \mathcal{A}_{6\pi}^\text{EFT}&=&\frac{1}{2^3}\[c^{(3)} p^{(3)} +(a^{(2)})^2 p^{\text{EFT}(3)}_l\]+\frac{1}{2^4} \[c_A^{(4)} p_A^{(4)}+ c_B^{(4)} p_B^{(4)} +a^{(2)}a^{(3)}p_l^{\text{EFT}(4)}\]\nn\\
    &&+ \frac{1}{2^5}\[c_A^{(5)} p_A^{(5)} + c_B^{(5)} p_B^{(5)} + c_C^{(5)} p_C^{(5)} + a^{(2)}a^{(4)} p_{l\,A}^{\text{EFT}(5)}+ (a^{(3)})^2 p_{l\,B}^{\text{EFT}(5)}\] \nn\\
    &&+\frac{1}{2^6}\[c_A^{(6)} p_A^{(6)} + c_B^{(6)} p_B^{(6)} + c_C^{(6)} p_C^{(6)} + c_D^{(6)} p_D^{(6)} + c_E^{(6)} p_E^{(6)}+ c_F^{(6)} p_F^{(6)}\] \\
    && +\frac{1}{2^6}\[c_G^{(6)}p_G^{(6)} + c_H^{(6)} p_H^{(6)} + a^{(2)}a^{(5)} p_{l\, A}^{\text{EFT}(6)} + a^{(3)}a^{(4)} p_{l\, B}^{\text{EFT}(6)}\]+\[\text{poles}\]+\mathcal{O}(s_i,t_{ij})^7\nn,
\end{eqnarray}
Note that the additional factors of $2^{-n}$ arise from $2 p\cdot q=(p+q)^2$ for massless on-shell momenta $p,q$. We again stress that contact terms in appendix \ref{appendix basis EFT interactions} are on-shell equivalent to the UV polynomials in appendix \ref{appendix explicit polynomials}, which is why they arise in the amplitude above. The above equation defines the normalisation for the light exchange polynomials in the EFT. In order to apply the bounds we obtained earlier, we now need to account for the shifts that arise from the different light remainders. In particular, we have
\begin{eqnarray}\label{eq compare light polynomials UV-IR}
    p_l^{\text{EFT}(3)}-p_l^{(3)}&=&0\\
    p_l^{\text{EFT}(4)}-p_l^{(4)}&=& 4\, p_B^{(4)}\nn\\
    p_{l\,A}^{\text{EFT}(5)}-p_{l\,A}^{(5)}&=&4\,p_A^{(5)}-2\,p_B^{(5)}-9\,p_C^{(5)}\nn\\
    p_{l\,B}^{\text{EFT}(5)}-p_{l\,B}^{(5)}&=&4\,p_A^{(5)}-2\,p_B^{(5)}-12\,p_C^{(5)}\nn\\
    p_{l\,A}^{\text{EFT}(6)}-p_{l\,A}^{(6)}&=&-6 \,p_A^{(6)}+6\,p_B^{(6)}-9\,p_C^{(6)}-6\,p_D^{(6)}+3\,p_E^{(6)}+p_F^{(6)}\nn\\
    p_{l\,B}^{\text{EFT}(6)}-p_{l\,B}^{(6)}&=&- 2\,p_A^{(6)}+2\,p_B^{(6)}-9\,p_C^{(6)}+3\,p_E^{(6)}+3\,p_F^{(6)}\nn.
\end{eqnarray}
This in turn allows us to expand the amplitude purely in terms of polynomials used in the UV calculation. This allows us to read off the EFT analogue of the bounds \eqref{eq postivity bound new basis 1} and \eqref{eq postivity bound new basis 2}.
\begin{eqnarray}\label{eq 6pt expanded eft uv basis}
    \mathcal{A}_{6\pi}^{\text{EFT}}&=&\frac{1}{2^3}\[c^{(3)} p^{(3)} +(a^{(2)})^2\, p^{(3)}_l\]+\frac{1}{2^4} \[c_A^{(4)}p_A^{(4)}+ \(c_B^{(4)}+4\, a^{(2)}a^{(3)}\)p_B^{(4)} + a^{(2)}a^{(3)} \,p_l^{(4)}\]\nn\\
    &&+ \frac{1}{2^5}\[\(c_A^{(5)} +4\, a^{(2)}  a^{(4)}+4\, (a^{(3)})^2\)p_A^{(5)} + \(c_B^{(5)} -2\,a^{(2)}a^{(4)} - 2\, (a^{(3)})^2\)p_B^{(5)} \]\nn\\
    &&+\frac{1}{2^5} \[\(c_C^{(5)}-9\, a^{(2)}a^{(4)}-12\,(a^{(3)})^2\)p_C^{(5)} + a^{(2)} a^{(4)}\, p^{(5)}_{l\,A}+(a^{(3)})^2 p_{l\,B}^{(5)}\]\nn\\
    &&+\frac{1}{2^6}\[\(c_A^{(6)} -6\, a^{(2)}a^{(5)}-2\, a^{(3)}a^{(4)}\)p_A^{(6)} +\(c_B^{(6)}+6\, a^{(2)}a^{(5)}+2\, a^{(3)}a^{(4)}\)p_B^{(6)}\] \nn\\
    &&+\frac{1}{2^6}\[\(c_C^{(6)}-9\, a^{(2)}a^{(5)}-9\, a^{(3)}a^{(4)}\) p_C^{(6)} + \(c_D^{(6)}-6\, a^{(2)}a^{(5)}\) p_D^{(6)}\] \nn\\
    &&+\frac{1}{2^6}\[\(c_E^{(6)}+3\, a^{(2)}a^{(5)}+3\, a^{(3)}a^{(4)}\)p_E^{(6)}+\(c_F^{(6)}+ a^{(2)}a^{(5)}+3\, a^{(3)}a^{(4)}\) p_F^{(6)}\] \nn\\
    && +\frac{1}{2^6} \[c_G^{(6)}p_G^{(6)} + c_H^{(6)} p_H^{(6)} + a^{(2)}a^{(5)} p_{l\, A}^{(6)}  + a^{(3)}a^{(4)} p_{l\, B}^{(6)}\]+\[\text{poles}\]+\mathcal{O}(s_i,t_{ij})^7
\end{eqnarray}

Expanded in this basis, the two positive matrices \eqref{eq positive matrices new basis} manifest as
\begin{equation}\label{eq postivity bound new basis 1}
    \begin{pmatrix}
        \(c_B^{(4)}+4\, a^{(2)}a^{(3)}\) & \(c_C^{(5)}-9\, a^{(2)}a^{(4)}-12\, (a^{(3)})^2\)\\
        \(c_C^{(5)}-9\, a^{(2)}a^{(4)}-12\, (a^{(3)})^2\) & \(-45 c_E^{(6)}+81 c_F^{(6)}+\frac{145}{12} c_G^{(6)}-54\, a^{(2)} a^{(5)}+ 108\,a^{(3)} a^{(4)}\)
    \end{pmatrix}\succeq 0
\end{equation}

\begin{equation}\label{eq postivity bound new basis 2}
    \begin{pmatrix}
        \frac{1}{3} c_G^{(6)} &\frac{1}{2} c_E^{(6)} -\frac{1}{24} c_G^{(6)} +\frac{3}{2}\, a^{(2)}a^{(5)}+ \frac{3}{2}\, a^{(3)}a^{(4)}\\
        \frac{1}{2} c_E^{(6)} -\frac{1}{24} c_G^{(6)} +\frac{3}{2}\, a^{(2)}a^{(5)}+ \frac{3}{2}\, a^{(3)}a^{(4)} & c_F^{(6)}+ a^{(2)} a^{(5)}+3\, a^{(3)} a^{(4)}
    \end{pmatrix}\succeq 0
\end{equation}
where we rescaled the different rows and columns accordingly to absorb the factors of $2^{-n}$ in \eqref{eq 6pt expanded eft}.

The above matrices represent analytic constraints that can be imposed on a shift symmetric single scalar EFT assuming it stems from a tree-level UV completion of the form \eqref{lagrangian N higgs}.

\subsection{Bounds in a Different Basis}\label{section bounds inf opt basis}
Let us now compare the results \eqref{eq postivity bound new basis 1} \eqref{eq postivity bound new basis 2} with the constraints obtained in the earlier work. For this, we project the basis of derivative interactions used in the previous section onto the basis of a generic single scalar EFT given in the appendix \ref{appendix eft basis change}. Since \cite{Kremminger:2026edr} considered an EFT without shift symmetry, it uses a larger set of interactions at each order. Its even shift-symmetric sector is on-shell equivalent modulo equations of motion and integration by parts to the appendix \ref{appendix basis EFT interactions}. Let us consider the image of the manifestly shift-symmetric basis projected onto this larger basis to compare the bounds resulting from the distinct UV theories. The four-point interactions up to tenth order in derivatives become
\begin{eqnarray}\label{deriv basis change 4point}
    &\(\frac{1}{2^3}\(\partial \pi\)^2\(\partial\pi\)^2\)&\rightarrow \frac{1}{2^2} \(\frac{1}{2^3} \pi^2 \Box^2 \pi^2\)\nn\\
    &\(\frac{1}{2^2}\(\partial^{(2)} \pi\)^2\(\partial\pi\)^2 \)&\rightarrow \frac{1}{2^2} \(\frac{1}{2^3} \pi^2 \Box^3 \pi^2\)\nn\\
    &\(\frac{1}{2^3}\(\partial^{(2)} \pi\)^2\(\partial^{(2)}\pi\)^2\) &\rightarrow \frac{1}{2^4} \(\frac{1}{2^3} \pi^2 \Box^4 \pi^2\)\nn\\
    &\(\frac{1}{2^2}\(\partial^{(3)} \pi\)^2\(\partial^{(2)}\pi\)^2\) &\rightarrow \frac{1}{2^4} \(\frac{1}{2^3} \pi^2 \Box^5 \pi^2\).
\end{eqnarray}
Since there is only one independent four-point interaction at each listed order, the only on-shell effect of the basis change is a rescaling of the associated Wilson coefficient. However, since this is not the case off-shell, one expects that the change in basis has an effect on the analytic contributions that emerge from the subtraction procedure outlined in section \ref{section evaluate amplitudes}. Specifically, analytic contributions extracted from two interactions that are on-shell equivalent differ by a local, crossing symmetric term. 

For concreteness, denote analytic exchange contributions in $\mathcal{A}_{6\pi}^\text{EFT}$ that arise from the new quartic EFT interactions in \eqref{deriv basis change 4point} by $P^{(n)}_l$. The normalisation for $P^{(n)}_l$ is chosen to match $p^{\text{EFT}(n)}_l$. The number of light contributions in \cite{Kremminger:2026edr} is noticeably higher, as is expected for an EFT with cubic and quintic interaction vertices. In order to consistently compare results, one has to project each of the polynomials in appendix \ref{appendix explicit polynomials} onto the full set involving all contact and exchange contributions in \cite{Kremminger:2026edr}. In doing so, one sees that every light-exchange contribution obtained here activates only a single $P^{(n)}_l$. In particular, we find 
\begin{eqnarray}\label{compare light between basis}
    &p_l^{\text{EFT} (3)} -P^{(3)}_l&= P_A^{(3)}-\frac{1}{2} P_B^{(3)} \nn\\
    &p_l^{\text{EFT} (4)} - P^{(4)}_l&= 2 P_A^{(4)}+6 P_B^{(4)}-2 P_C^{(4)}+P_D^{(4)}\nn\\
    &p_{l\,A}^{\text{EFT} (5)} -P^{(5)}_{l\,A}&=\frac{6}{5}P_A^{(5)}+\frac{3}{2}P_B^{(5)}-\frac{1}{2} P_C^{(5)}-P_D^{(5)} +\frac{3}{10}P_E^{(5)}\nn\\
    &p_{l\,B}^{\text{EFT} (5)} -P^{(5)}_{l\,B}&= \frac{3}{5}P_A^{(5)}+3 P_B^{(5)} - P_D^{(5)} +\frac{2}{5}P_E^{(5)}\nn\\
    &p_{l\,A}^{\text{EFT} (6)} -P^{(6)}_{l\,A}&= 2 P_A^{(6)}+3 P_B^{(6)} -4 P_C^{(6)}+2 P_D^{(6)}-\frac{5}{2} P_F^{(6)}+2 P_G^{(6)}-\frac{1}{2} P_H^{(6)}+ P_I^{(6)}\nn\\
    &p_{l\,B}^{\text{EFT} (6)} - P^{(6)}_{l\,B}&= - P_B^{(6)}+4 P_D^{(6)}-\frac{1}{2} P_F^{(6)}+ P_G^{(6)}-\frac{1}{2} P_H^{(6)}+3 P_I^{(6)}
\end{eqnarray}
Polynomials $P_K^{(n)}$ are the momentum space analogues of derivative interactions used in \cite{Kremminger:2026edr} and listed in the Appendix \ref{appendix eft basis change}.

This induces mixing between contact and exchange contributions when comparing different sets of derivative interactions. Matching the full analytic amplitude in the two different bases, we have
\begin{equation}
    \widetilde{\mathcal{A}}_{6\pi}^\text{contact}= \mathcal{A}_{6\pi}^\text{contact}+ \mathcal{A}_{6\pi}^\text{exchange}-\widetilde{\mathcal{A}}_{6\pi}^\text{exchange},
\end{equation}
where, again, the amplitude expanded in terms of the derivative interactions in the new basis is denoted with a tilde.  The difference in exchange contributions is captured by \eqref{compare light between basis}.

The precise projection of the contact interactions from appendix \ref{appendix basis EFT interactions} onto this new basis can be found in appendix \ref{appendix eft basis change}. Having expressed $\mathcal{A}_{6\pi}$ in this basis, we can compare the bounds obtained from \eqref{lagrangian N higgs} with the analogous bounds derived for a theory of $N$ scalars. For this, one needs to invert the projection for the set of Wilson coefficients that enter the bounds \eqref{eq postivity bound new basis 1}, \eqref{eq postivity bound new basis 2}. This process yields the following relations
\begin{eqnarray}
    c_B^{(4)}&=&2^4 \(4C_D^{(4)}\)-4 a^{(2)}a^{(3)}\nn\\
    c_C^{(5)}&=&2^5\(-30 C_E^{(5)}\)+9 a^{(2)}a^{(4)}+12 (a^{(3)})^2\nn\\
    c_E^{(6)}&=&2^6\(-6C_H^{(6)}-18C_J^{(6)}+\frac{7}{4} C_L^{(6)}\)- 3a^{(2)}a^{(5)}- 3a^{(3)}a^{(4)}\nn\\
    c_F^{(6)}&=&2^6 \(C_I^{(6)}-9C_J^{(6)}+C_L^{(6)}\)- a^{(2)}a^{(5)}-3 a^{(3)}a^{(4)}\nn\\
    c_G^{(6)}&=&2^6\(C_L^{(6)}\),
\end{eqnarray}
where the factors of $2^{-n}$ originate from comparing inner products of massless on-shell momenta to squares thereof, i.e., from comparing $p\cdot q$ to $(p+q)^2$. Note how this transformation exactly absorbs all the mixing contributions seen in \eqref{eq postivity bound new basis 1}, \eqref{eq postivity bound new basis 2}. Rescaling the bounds by the corresponding factors of $2^{-n}$, the resulting inequalities are
\begin{equation}
    \begin{pmatrix}
        C_D^{(4)}& C_E^{(5)}\\
        C_E^{(5)}&\(\frac{6}{5} C_H^{(6)} +\frac{9}{25} C_I^{(6)}+\frac{9}{25} C_J^{(6)}+\frac{43}{675}C_L^{(6)}\)
    \end{pmatrix} \succeq 0
\end{equation} 
\begin{equation}
    \begin{pmatrix}
        \frac{1}{27}C_L^{(6)}& \(C_H^{(6)}+3C_J^{(6)}-\frac{5}{18}C_L^{(6)}\)\\
        \(C_H^{(6)}+3C_J^{(6)}-\frac{5}{18}C_L^{(6)}\)&\(C_I^{(6)}-9 C_J^{(6)}+C_L^{(6)}\)
    \end{pmatrix} \succeq 0
\end{equation} 
We stress that while these inequalities are similar to translating the UV statements \eqref{improved bound UV scalar basis mixed order}, \eqref{improved bound UV scalar basis 6th order} directly into the EFT, they differ when regarded as functions of the unrestricted EFT coefficients $c_I^{(n)}$. The reason for this stems from the fact that the general shift symmetric EFT includes structures that are not generated from the considered UV model \eqref{lagrangian N higgs}. In particular, the interaction proportional to $c_H^{(6)}$ in appendix \ref{appendix basis EFT interactions} does not get generated from the UV ansatz \eqref{lagrangian N higgs}. Stated differently, if expanded in the chosen EFT basis, only shift-symmetric theories with $c_H^{(6)}=0$ admit a UV-completion of the form \eqref{lagrangian N higgs} in the first place. Notice that the projection of the shift-symmetric basis interaction implies relations
\begin{equation}
    2^6 C_J^{(6)}=\frac{1}{9} c_G^{(6)}+\frac{1}{36}c_H^{(6)} \hspace{2cm} 2^6 C_L^{(6)}=c_G^{(6)},
\end{equation}
as outlined in appendix \ref{appendix eft basis change}. We deduce that in the $c_H^{(6)}=0$ subspace $9 \, C_J^{(6)}= C_L^{(6)}$, as can be observed from the analogue projection in the UV. On this subspace, the two forms of the inequalities coincide. The present UV calculation does not determine which extension, if either, remains positive outside of this $c_H^{(6)}=0$ subspace.

\section{Conclusion}\label{section conclusion}
The present work studies what positivity properties can be imposed on a single scalar EFT by embedding it into a tree-level UV-completion that involves $N+1$ scalars, arbitrarily charged under $N$ $U(1)$ gauge fields. There, the light degree of freedom emerges as the single Goldstone boson that remains after expanding all $N+1$ scalars around their minima, turning all $N$ vector fields massive. Integrating out all massive degrees of freedom in this action gives the effective action for the Goldstone EFT, from which the four- and six-point amplitudes were calculated. Expanding the result at low energies, we construct sign-definite combinations out of the resulting expansion coefficients. Changing perspective, we then impose these high-energy \textit{identities} on a generic single Goldstone EFT, where they yield \textit{constraints} on its Wilson coefficients. A violation of the bounds then implies that the EFT is inconsistent with the particular UV-completion considered. 

In this way, we derive non-linear constraints on the scattering amplitude of six Goldstone particles. The related Wilson coefficients combine into positive semidefinite matrices, as stated in Eqs. \eqref{eq postivity bound new basis 1}, \eqref{eq postivity bound new basis 2}. These inequalities correspond to novel constraints on the interactions of six particles in a shift-symmetric EFT with an additional $\mathbb{Z}_2$ symmetry, derived from the full (connected, tree-level) amplitude in $D=4$. In particular, they hold modulo the Gram constraint \eqref{def gram constraint}.

It is insightful to see these results in light of previous work such as \cite{Kremminger:2026edr}, where the UV theory considered only involved scalar fields. In order to allow for a straightforward comparison, we project the shift-symmetric Goldstone EFT on the full basis of derivative interactions chosen there. As one may expect, the two distinct UV theories do not directly give rise to the same bounds in the EFT. However, it turns out that the constraints obtained in these two contexts are nonetheless consistent with each other: as we outline in section \ref{section compare inf opt UV}, the present UV model projects onto certain contributions that were not activated by a purely scalar theory. Remarkably, in the part of EFT parameter space where these terms vanish, the bounds derived from the distinct UV-completions agree.

We state the connection between these different UV contexts in two ways. We first project the UV Goldstone amplitude on the basis of derivative interactions for a generic single-scalar EFT. We see that definite statements arise from Lagrangian \eqref{lagrangian N higgs} and that they agree with the analogous bounds derived in \cite{Kremminger:2026edr} for the part of the parameter space that admits a scalar UV-completion. In addition to this, we match the UV amplitude to a general single Goldstone EFT, which involves additional interactions not activated by our specific ansatz \eqref{lagrangian N higgs}. This allows us to translate the stated UV identities into IR constraints. We then further project the shift-symmetric interactions onto the general basis used in \cite{Kremminger:2026edr}. The inequalities resulting from these two approaches then agree in the part of the EFT parameter space that admits a fitting UV-completion. For the interactions listed in appendix \ref{appendix basis EFT interactions} this particularly restricts to the $c_H^{(6)}=0$ subspace. In this subspace, constraints obtained from both methods (first projecting the UV and then matching to the IR or vice versa) agree.

This leads us to suggest a new version of the mentioned inequalities that are consistent with \textit{either} of the two UV-completions. However, the positivity of the more general matrices \eqref{intro projected bound 1}, \eqref{intro projected bound 2} outside the two classes of UV completions considered here remains conjectural. Still, their reduction to the bounds in \cite{Kremminger:2026edr} for $C_L^{(6)}=0$ and the projections of Eqs. \eqref{intro bound shift sym basis 1} and \eqref{intro bound shift sym basis 2} for vanishing five-point amplitudes and $9\, C_J^{(6)}=C_L^{(6)}$ (which are necessary to admit UV-completions of the corresponding types) motivates such an extension. A direct test of the proposed extension would be to construct a UV completion generating both a nonzero five-point amplitude and a nonzero $C_L^{(6)}$, and evaluate the two matrices in this theory.

\acknowledgments
AJT is supported by the STFC Consolidated Grant ST/X000575/1 and STFC Consolidated Award UKRI4230: Abdus Salam Centre for Theoretical Physics at Imperial College London. SK is supported by an STFC studentship. The algebraic computations in this work were carried out via Wolfram Mathematica. The authors also acknowledge the use of GPT-6 Astra as a supportive tool for debugging the associated computational scripts.

\newpage
\appendix
\section{Polynomials in Six-Point Functions}\label{appendix explicit polynomials}
We collect the different polynomials in which we expand the six-point Goldstone amplitude in \eqref{eq 6point expanded}. We also add the polynomial $p_H^{(6)}$ which captures the additional derivative interaction in the Appendix \ref{appendix basis EFT interactions} that is not activated in the UV amplitude. The sums should be understood as \\

${\sum_{\sigma \in S_6}f(p_i,p_j,p_k,p_l,p_m,p_n)\equiv \sum_{\sigma \in S_6}f(p_{\sigma(1)},p_{\sigma(2)},p_{\sigma(3)},p_{\sigma(4)},p_{\sigma(5)},p_{\sigma(6)})}$.

\subsection{Heavy Exchange Polynomials}
\begin{eqnarray}
    p^{(3)}  &=& \frac{1}{48} \sum_{\sigma \in S_6} \(-(p_i+p_j)^2\) \(-(p_k+p_l)^2\) \(-(p_m+p_n)^2\)\nn\\
    p^{(4)}_A&=& \frac{1}{16} \sum_{\sigma \in S_6} \(-(p_i+p_j)^2\)^2 \(-(p_k+p_l)^2\) \(-(p_m+p_n)^2\)\nn\\
    p^{(4)}_B&=& \frac{1}{8} \sum_{\sigma \in S_6}\(-(p_i+p_j)^2\) \(-(p_i+p_k)^2\) \(-(p_l+p_m)^2\) \(-(p_l+p_n)^2\)\nn\\
    p^{(5)}_A&=& \frac{1}{16} \sum_{\sigma \in S_6} \(-(p_i+p_j)^2\)^2 \(-(p_k+p_l)^2\)^2 \(-(p_m+p_n)^2\)\nn\\
    p^{(5)}_B&=& \frac{1}{16} \sum_{\sigma \in S_6} \(-(p_i+p_j)^2\)^3 \(-(p_k+p_l)^2\) \(-(p_m+p_n)^2\)\nn\\
    p^{(5)}_C&=& \frac{1}{12} \sum_{\sigma \in S_6} \(-(p_i+p_j)^2\) \(-(p_i+p_k)^2\) \(-(p_l+p_m)^2\) \(-(p_m+p_n)^2\) \(-(p_n+p_l)^2\)\nn\\
    p^{(6)}_A&=& \frac{1}{16} \sum_{\sigma \in S_6} \(-(p_i+p_j)^2\)^4 \(-(p_k+p_l)^2\) \(-(p_m+p_n)^2\)\nn\\
    p^{(6)}_B&=& \frac{1}{8} \sum_{\sigma \in S_6} \(-(p_i+p_j)^2\)^3 \(-(p_k+p_l)^2\)^2 \(-(p_m+p_n)^2\)\nn\\
    p^{(6)}_C&=& \frac{1}{48} \sum_{\sigma \in S_6} \(-(p_i+p_j)^2\)^2 \(-(p_k+p_l)^2\)^2 \(-(p_m+p_n)^2\)^2\nn\\
    p^{(6)}_D&=& \frac{1}{12} \sum_{\sigma \in S_6} \(-(p_i+p_j)^2\)^3  \(-(p_k+p_l)^2\) \(-(p_k+p_m)^2\) \(-(p_k+p_n)^2\)\nn\\
    p^{(6)}_E&=& \frac{1}{4} \sum_{\sigma \in S_6} \(-(p_i+p_j)^2\)^2 \(-(p_k+p_l)^2\)^2 \(-(p_k+p_m)^2\) \(-(p_l+p_n)^2\)\nn\\
    p^{(6)}_F&=& \frac{1}{2} \sum_{\sigma \in S_6} \(-(p_i+p_j)^2\)^2 \(-(p_i+p_k)^2\) \(-(p_l+p_m)^2\)^2 \(-(p_l+p_n)^2\)\nn\\
    p^{(6)}_G&=& \frac{1}{4} \sum_{\sigma \in S_6} \(-(p_i+p_j)^2\) \(-(p_j+p_k)^2\) \(-(p_k+p_l)^2\) \(-(p_l+p_i)^2\) \(-(p_i+p_m)^2\) \(-(p_k+p_n)^2\)\nn\\
    p_H^{(6)}&=& \frac{1}{72}\sum_{\sigma \in S_6} \(-(p_i+p_j)^2\)  \(-(p_j+p_k)^2\) \(-(p_i+p_k)^2\) \(-(p_l+p_m)^2\)  \(-(p_m+p_n)^2\) \(-(p_l+p_n)^2\)\nn
\end{eqnarray}
\subsection{Light Exchanges}
In order to extract analytic amplitude contributions from diagrams that involve massless propagators, we need to specify a pole splitting prescription. As outlined in the main text, we keep the prescription used in \cite{Kremminger:2026edr}, where
\begin{itemize}
    \item if the light propagator depends on a single Mandelstam variable, it goes on-shell. Otherwise
    \item if the denominator involves $s_2$, interpret it as a pole in $s_2$. Otherwise
    \item if the denominator involves $t_{24}$, interpret it as a pole in $t_{24}$. Otherwise
    \item interpret it as a pole in $t_{35}$.
\end{itemize}
For each channel, we subtract its full light-pole term, evaluating the numerator and all remaining propagator factors at the pole while keeping the other Mandelstam variables fixed. This subtraction is performed before imposing the four-dimensional Gram constraint. An example of this procedure is discussed in \eqref{eq example pole spliting} in the main text. We then expand the regular remainder in the heavy mass limit.

The only context in which massless propagators arise in the considered scattering process is the middle leg in diagrams such as \eqref{diagram 1 light pole example}. For concreteness, let us list the specific replacement rules that this prescription implies for the ten distinct light propagators. Here, (ijk)(lmn) are all diagrams with the massless propagator carrying momentum $(p_i+p_j+p_k)$.

\begin{table}[h!]
\hspace{-1.5cm}
\begin{tabular}{c|c|c}
    Diagrams & Light Denominator & Pole Position\\
    (123)(456) & $-s_2$& $s_2\rightarrow0$\\
    (124)(356) & $-s_1+s_2-s_3+t_{34}$& $s_2\rightarrow s_1+s_3-t_{34}$\\
    (125)(346) & $-s_1+s_3-t_{34}+t_{35}$&$t_{35}\rightarrow s_1-s_3+t_{34}$\\
    (126)(345) & $-t_{35}$&$t_{35}\rightarrow0$\\
    (134)(256) & $s_1-s_3+t_{24}-t_{34}$&$t_{24}\rightarrow-s_1+s_3+t_{34}$\\
    (135)(246) & $s_1-s_2+s_3+t_{23}-t_{24}+t_{25}+t_{34}-t_{35}+t_{45}$&$s_2\rightarrow s_1+s_3+t_{23}-t_{24}+t_{25}+t_{34}-t_{35}+t_{45}$\\
    (136)(245) & $t_{23}-t_{25}+t_{35}-t_{45}$&$t_{35}\rightarrow -t_{23}+t_{25}+t_{45}$\\
    (145)(236) & $s_2-t_{23}+t_{25}-t_{45}$&$s_2\rightarrow t_{23}-t_{25}+t_{45}$\\
    (146)(235) & $-t_{23}+t_{24}-t_{25}+t_{45}$&$t_{24}\rightarrow t_{23}+t_{25}-t_{45}$\\
    (156)(234) & $-t_{24}$&$t_{24}\rightarrow0$
\end{tabular}
\end{table}

We then expand in the limit where exchange momenta are much smaller than particle masses. This expansion is what generates the different light polynomials. Note that this prescription is applied before imposing the four-dimensional Gram constraint on the result. 

By expanding the remaining massive propagators in the small momentum limit, we obtain the following Wilson coefficients. We normalise the light polynomials so that their coefficients in the EFT amplitude are the indicated products of quartic couplings, multiplied by the common factor of $2^{-n}$ in \eqref{eq 6pt expanded eft uv basis}. This fixes the normalisation of the associated coefficients listed below.
\begin{eqnarray}
    &&p_l^{(3)} \qquad \gamma_l^{(3)}=\frac{1}{8} \sum_{ij} \frac{c_i^2 c_j^2}{m_i^2 m_j^2} \hspace{3cm} p_l^{(4)}  \qquad \gamma_l^{(4)}=\frac{1}{16} \sum_{ij} \frac{c_i^2 c_j^2}{m_i^2 m_j^4}\nn\\
    &&p_{l\,A}^{(5)} \qquad \gamma_{l\,A}^{(5)}=\frac{1}{8} \sum_{ij} \frac{c_i^2 c_j^2}{m_i^2 m_j^6} \hspace{3cm} p_{l\,B}^{(5)} \qquad \gamma_{l\,B}^{(5)}=\frac{1}{32} \sum_{ij} \frac{c_i^2 c_j^2}{m_i^4 m_j^4}\nn\\
    &&p_{l\,A}^{(6)} \qquad \gamma_{l\,A}^{(6)}=\frac{1}{16} \sum_{ij} \frac{c_i^2 c_j^2}{m_i^2 m_j^8} \hspace{3cm} p_{l\,B}^{(6)} \qquad \gamma_{l\,B}^{(6)}=\frac{1}{16} \sum_{ij} \frac{c_i^2 c_j^2}{m_i^4 m_j^6}
\end{eqnarray}
At fifth order we see two distinguishable contributions. They arise from either expanding the two heavy propagators to second and zeroth, or each to first order in momenta. In particular, the polynomial $p_{l\, A}^{(5)}$ corresponds to expansion orders $(2,0)+(0,2)$, with $p_{l\, B}^{(5)}$ being $(1,1)$. At sixth order, $p_{l\, A}^{(6)}$ corresponds to $(3,0)+(0,3)$ and $p_{l\, B}^{(6)}$ to $(2,1)+(1,2)$. Note that, although the full amplitude remains crossing-symmetric throughout, the resulting light polynomials aren't so necessarily since our stated prescription includes a specific ordering. Therefore they also admit no clean orbit sum representation compared to the heavy exchange contributions. To be explicit, we list the lowest order polynomial that we obtained in this manner here.
\begin{eqnarray}
    p^{(3)}_l&=&-2s_1^3 + 4 s_1^2 s_2 - 4 s_1 s_2 s_3 + 4 s_2 s_3^2 - 2 s_3^3 - 6 s_1^2 t_{23} + 8 s_1 s_2 t_{23} + 6 s_1 s_3 t_{23} - 16 s_2 s_3 t_{23} + 8 s_3^2 t_{23} \nn\\
    &&- 6 s_1 t_{23}^2 + 4 s_2 t_{23}^2 + 8 s_3 t_{23}^2 - 2 t_{23}^3 + 6 s_1^2 t_{24} - 6 s_1 s_2 t_{24} + 4 s_2^2 t_{24} + 2 s_1 s_3 t_{24} + 4 s_3^2 t_{24} + 6 s_1 t_{23} t_{24} \nn\\
    &&- 12 s_3 t_{23} t_{24} + 4 t_{23}^2 t_{24} - 4 s_1 t_{24}^2 + 2 s_2 t_{24}^2 - 2 s_3 t_{24}^2 - 2 t_{23} t_{24}^2 + 2 t_{24}^3 - 6 s_1^2 t_{25} + 6 s_1 s_2 t_{25} - 4 s_2^2 t_{25} \nn\\
    &&- 8 s_1 s_3 t_{25} + 6 s_2 s_3 t_{25} - 6 s_3^2 t_{25} - 4 s_1 t_{23} t_{25} + 4 s_3 t_{23} t_{25} + 10 s_1 t_{24} t_{25} - 4 s_2 t_{24} t_{25} + 10 s_3 t_{24} t_{25} \nn\\
    &&- 4 t_{24}^2 t_{25} - 8 s_1 t_{25}^2 + 4 s_2 t_{25}^2 - 8 s_3 t_{25}^2 + 8 t_{24} t_{25}^2 - 4 t_{25}^3 - 4 s_2^2 t_{34} + 8 s_1 s_3 t_{34} - 4 s_1 t_{23} t_{34} + 6 s_2 t_{23} t_{34} \nn\\
    &&+ 4 s_3 t_{23} t_{34} - 6 t_{23}^2 t_{34} - 4 s_2 t_{24} t_{34} + 10 t_{23} t_{24} t_{34} - 4 t_{24}^2 t_{34} + 4 s_1 t_{25} t_{34} - 4 s_2 t_{25} t_{34} + 4 s_3 t_{25} t_{34} \nn\\
    &&+ 4 t_{23} t_{25} t_{34} - 10 t_{24} t_{25} t_{34} + 6 t_{25}^2 t_{34} + 4 s_2 t_{34}^2 - 8 t_{23} t_{34}^2 + 8 t_{24} t_{34}^2 + 6 t_{25} t_{34}^2 - 4 t_{34}^3 + 4 s_1^2 t_{35} + 4 s_2^2 t_{35}\nn\\
    &&+ 2 s_1 s_3 t_{35} - 6 s_2 s_3 t_{35} + 6 s_3^2 t_{35} + 6 s_1 t_{23} t_{35} - 6 s_2 t_{23} t_{35} - 2 s_3 t_{23} t_{35} + 6 t_{23}^2 t_{35} - 8 s_1 t_{24} t_{35} + 8 s_2 t_{24} t_{35}\nn\\
    &&- 8 s_3 t_{24} t_{35} - 8 t_{23} t_{24} t_{35} + 6 t_{24}^2 t_{35} + 10 s_1 t_{25} t_{35} - 4 s_2 t_{25} t_{35} + 10 s_3 t_{25} t_{35} - 6 t_{24} t_{25} t_{35} + 8 t_{25}^2 t_{35} \nn\\
    &&- 4 s_2 t_{34} t_{35} + 10 t_{23} t_{34} t_{35} - 6 t_{24} t_{34} t_{35} - 10 t_{25} t_{34} t_{35} + 8 t_{34}^2 t_{35} - 2 s_1 t_{35}^2 + 2 s_2 t_{35}^2 - 4 s_3 t_{35}^2 - 4 t_{23} t_{35}^2 \nn\\
    &&+6 t_{24} t_{35}^2 - 4 t_{25} t_{35}^2 - 4 t_{34} t_{35}^2 + 2 t_{35}^3 + 8 s_1^2 t_{45} - 16 s_1 s_2 t_{45} + 6 s_1 s_3 t_{45} + 8 s_2 s_3 t_{45} - 6 s_3^2 t_{45} + 6 s_1 t_{23} t_{45} \nn\\
    &&- 4 s_2 t_{23} t_{45} + 6 s_3 t_{23} t_{45} - 2 s_1 t_{24} t_{45} - 6 s_2 t_{24} t_{45} + 6 s_3 t_{24} t_{45} + 2 t_{23} t_{24} t_{45} - 4 t_{24}^2 t_{45} + 4 s_1 t_{25} t_{45}\nn\\
    &&- 4 s_3 t_{25} t_{45} + 8 t_{23} t_{25} t_{45} + 4 s_1 t_{34} t_{45} + 6 s_2 t_{34} t_{45} - 4 s_3 t_{34} t_{45} - 8 t_{23} t_{34} t_{45} + 10 t_{24} t_{34} t_{45} + 4 t_{25} t_{34} t_{45} \nn\\
    &&- 8 t_{34}^2 t_{45} - 12 s_1 t_{35} t_{45} + 6 s_3 t_{35} t_{45} + 2 t_{23} t_{35} t_{45} - 8 t_{24} t_{35} t_{45} + 10 t_{34} t_{35} t_{45} - 2 t_{35}^2 t_{45} + 8 s_1 t_{45}^2 \nn\\
    &&+ 4 s_2 t_{45}^2 - 6 s_3 t_{45}^2 + 6 t_{24} t_{45}^2 - 6 t_{34} t_{45}^2 + 4 t_{35} t_{45}^2 - 2 t_{45}^3
\end{eqnarray}

\section{Wilson Coefficients from UV-Ansatz}\label{appendix explicit coefficients}
Here we list the explicit form of all Wilson coefficients, as obtained from expanding the six-point amplitude \eqref{eq 6point expanded} in terms of the polynomials listed in appendix \ref{appendix explicit polynomials}.
\begin{eqnarray}
    \gamma^{(3)}&=&-\frac{3}{8} \sum_{ij} \frac{c_i c_{ij} c_j}{m_i^2 m_j^2}+\frac{3}{4}\sum_{aij} \frac{k_{ai} k_{aj} c_i c_j}{M_a^2m_i^2 m_j^2}+\frac{1}{8}\sum_{ijk} \frac{c_{ijk} c_i c_j c_k}{m_i^2 m_j^2 m_k^2} \\
    \gamma_A^{(4)}&=& -\frac{1}{4}\sum_{ij} \frac{c_{ij} c_i c_j}{m_i^2 m_j^4}+ \frac{1}{8}\sum_{aij} \frac{k_{ai}k_{aj}c_i c_j}{M_a^4 m_i^2 m_j^4}(4 M_a^2+m_j^2)+ \frac{1}{8}\sum_{ijk} \frac{c_{ijk} c_i c_j c_k}{m_i^2 m_j^2 m_k^4} \\
    \gamma_B^{(4)}&=& \frac{1}{4}\sum_{aij}\frac{k_{ai} k_{aj} c_i c_j}{M_a^4 m_i^2 m_j^2}\\
    \gamma_A^{(5)}&=& -\frac{1}{8}\sum_{ij} \frac{c_{ij} c_i c_j}{m_i^4 m_j^4}+\frac{1}{4}\sum_{aij} \frac{k_{ai}k_{aj}c_i c_j}{M_a^4m_i^4 m_j^4}(M_a^2+2m_i^2)+\frac{1}{8} \sum_{ijk} \frac{c_{ijk}c_ic_j c_k}{m_i^2 m_j^4 m_k^4} \\
    \gamma_B^{(5)}&=&-\frac{1}{4}\sum_{ij} \frac{c_{ij} c_i c_j}{m_i^2 m_j^6}+\frac{1}{8}\sum_{aij} \frac{k_{ai}k_{aj}c_i c_j}{M_a^6m_i^2 m_j^6}(4M_a^4+m_j^4)+\frac{1}{8} \sum_{ijk} \frac{c_{ijk}c_ic_j c_k}{m_i^2 m_j^2 m_k^6}\\
    \gamma_C^{(5)}&=&-\frac{1}{8}\sum_{aij} \frac{k_{ai}k_{aj}c_i c_j}{M_a^6 m_i^2 m_j^4}(9 M_a^2+4 m_j^2)\\
    \gamma^{(6)}_A&=& -\frac{1}{4} \sum_{ij} \frac{c_{ij}c_i c_j}{m_i^2 m_j^8}+\frac{1}{64}\sum_{aij}\frac{k_{ai}k_{aj}c_i c_j}{M_a^8 m_i^2 m_j^8}(32 M_a^6 - m_j^6)+\frac{1}{8} \sum_{ijk}\frac{c_{ijk} c_i c_j c_k}{m_i^2 m_j^2 m_k^8}\\
    \gamma^{(6)}_B&=&-\frac{1}{8} \sum_{ij} \frac{c_{ij} c_i c_j}{m_i^4 m_j^6} + \frac{1}{64} \sum_{aij} \frac{k_{ai} k_{aj} c_i c_j}{M_a^8 m_i^4 m_j^6} (16 M_a^6 +16 M_a^4 m_i^2 +8M_a^4 m_j^2 +16M_a^2 m_i^2 m_j^2 +9 m_i^2 m_j^4)\nn\\
    &&+\frac{1}{8}\sum_{ijk}\frac{c_{ijk}c_i c_j c_k}{m_i^2 m_j^4 m_k^6} \\
    \gamma_C^{(6)}&=&-\frac{3}{32}\sum_{aij} \frac{k_{ai} k_{aj}c_i c_j}{M_a^8 m_i^4 m_j^4}(4 M_a^4 +12 M_a^2 m_i^2 +9m_i^2 m_j^2) +\frac{1}{8}\sum_{ijk} \frac{c_{ijk}c_i c_j c_k}{m_i^4 m_j^4 m_k^4}\\
    \gamma_D^{(6)}&=&-\frac{1}{32} \sum_{aij} \frac{k_{ai}k_{aj} c_i c_j}{M_a^8 m_i^2 m_j^6}(12 M_a^4 +4M_a^2 m_j^2 +3 m_j^4)\\
    \gamma_E^{(6)}&=&\frac{1}{64} \sum_{aij} \frac{k_{ai}k_{aj} c_i c_j}{M_a^8 m_i^2 m_j^4}(8M_a^2 +9 m_j^2)\\
    \gamma_F^{(6)}&=&\frac{1}{16} \sum_{aij} \frac{k_{ai}k_{aj} c_i c_j}{M_a^8 m_i^4 m_j^4}(M_a^4 +2 M_a^2 m_i^2 +m_i^2m_j^2)\\
    \gamma_G^{(6)}&=& \frac{3}{16} \sum_{aij}\frac{k_{ai} k_{aj} c_i c_j}{M_a^8 m_i^2 m_j^2}
\end{eqnarray}

\section{Basis of Derivative Interactions for Single Goldstone EFT}\label{appendix basis EFT interactions}
Here we list a basis of parity-even derivative interactions for a single shift-symmetric scalar field with an additional $\mathbb{Z}_2$ symmetry $\pi\rightarrow-\pi$. We choose this basis to be in line with the polynomial basis in \eqref{eq 6point expanded} in order to simplify the matching procedure. We write $\partial^{(n)}\pi = \partial_{\mu_1...\mu_n}\pi$, $(\Delta\pi)_{\mu \nu}=\partial_{\mu \nu \rho} \pi \partial^\rho \pi$.
\subsection{Four Field Operators}
\begin{flalign}
\begin{array}{ll}
    O(\Lambda^{-4}): &  \frac{a^{(2)}}{2^3} (\partial \pi)^2 (\partial \pi)^2\\
    O(\Lambda^{-6}): & \frac{a^{(3)}}{2^2} (\partial^{(2)} \pi)^2 (\partial \pi)^2 \\
    O(\Lambda^{-8}): &  \frac{a^{(4)}}{2^3} (\partial^{(2)} \pi)^2 (\partial^{(2)} \pi)^2\\
    O(\Lambda^{-10}): &  \frac{a^{(5)}}{2^2} (\partial^{(3)} \pi)^2 (\partial^{(2)} \pi)^2\\
    O(\Lambda^{-12}): & \frac{a_A^{(6)}}{2^3} (\partial^{(3)} \pi)^2 (\partial^{(3)} \pi)^2 \qquad \frac{a_B^{(6)}}{2^2} \text{tr}(\partial_{\mu \alpha \beta} \pi \, \partial^{\alpha \beta \nu} \pi)^2\\
    O(\Lambda^{-14}): & \frac{a^{(7)}}{2^2} (\partial^{(4)} \pi)^2 (\partial^{(3)} \pi)^2 \\
\end{array}
\end{flalign}
    
\subsection{Six Field Operators}
\begin{flalign}
\begin{array}{ll}
    O(\Lambda^{-8}): & \frac{c^{(3)}}{3! \, 2^3} (\partial \pi)^2 (\partial \pi)^2 (\partial \pi)^2 \\
    O(\Lambda^{-{10}}): & \frac{c_A^{(4)}}{2^4} (\partial^{(2)} \pi)^2 (\partial \pi)^2 (\partial \pi)^2 \qquad \frac{c_B^{(4)}}{2^3} (\partial_{\mu \nu} \pi \partial^\mu \pi \partial^\nu \pi)^2\\
    O(\Lambda^{-12}): & \frac{c_A^{(5)}}{2^4} (\partial^{(2)} \pi)^2 (\partial^{(2)} \pi)^2 (\partial \pi)^2 \qquad \frac{c_B^{(5)}}{2^4} (\partial^{(3)} \pi)^2 (\partial \pi)^2 (\partial \pi)^2 \qquad \frac{c_C^{(5)}}{3! \, 2} (\partial_{\mu \nu} \pi \partial^\mu \pi \partial^\nu \pi) \, \text{tr} (\partial^{(2)}\pi)^3\\
    O(\Lambda^{-14}): & \frac{c_A^{(6)}}{2^4} (\partial^{(4)} \pi)^2 (\partial \pi)^2 (\partial \pi)^2 \qquad \frac{c_B^{(6)}}{2^3} (\partial^{(3)} \pi)^2 (\partial^{(2)} \pi)^2 (\partial \pi)^2 \qquad \frac{c_C^{(6)}}{3! \, 2^3} (\partial^{(2)} \pi)^2 (\partial^{(2)} \pi)^2 (\partial^{(2)} \pi)^2 \\
    & \frac{c_D^{(6)}}{3! \, 2} (\partial^{(3)} \pi)^2 (\partial_{\mu \nu \rho} \pi \partial^\mu \pi \partial^\nu \pi \partial^\rho \pi) \qquad \frac{c_E^{(6)}}{2^2} (\partial^{(2)} \pi)^2 \, \text{tr}(\Delta\pi)^2 \qquad \frac{c_F^{(6)}}{2} (\partial_{\mu \nu\rho} \pi \partial^{\mu\nu} \pi \partial^\rho \pi)^2\\
    &\frac{c_G^{(6)}}{4} \text{tr}(\Delta\pi \cdot \partial^{(2)} \pi)^2 \qquad \frac{c_H^{(6)}}{3!\, 3! \, 2} \(\text{tr} (\partial^{(2)}\pi)^3\)^2
\end{array}
\end{flalign}

\section{EFT Basis Change}\label{appendix eft basis change}
We discuss the projection of the derivative interactions listed in appendix \ref{appendix basis EFT interactions} onto the basis used in \cite{Kremminger:2026edr}. For completeness, we list the corresponding quartic and sextic operators here, where we introduce the derivative ${D_A=(\sqrt{2}\partial_\mu,1,\Box)}$ with the internal metric $h^{AB}=\text{diag}(\eta^{\mu\nu},\sigma_x)$. This notation allows us to write $D_A\phi D^A\psi=\Box(\phi \psi)$, which we use to define the following derivative operators for our EFT basis
\begin{center}
    $(\Delta\phi)_{AB}=D_A D_B\phi, \qquad (\widetilde{\Delta}\phi)_{AB}=\Box(\phi D_A D_B \phi), \qquad (\widetilde{\widetilde{\Delta}}\phi)_{AB}=\Box^2(\phi D_A D_B \phi)$.
\end{center} 
\begin{itemize}
    \item \textbf{Four Fields}\\
    \begin{flalign*}
    \begin{array}{ll}
        {\cal O}(\Lambda^{-4}): & \frac{A^{(2)}}{8} \pi^2\Box^2\pi^2\\
        {\cal O}(\Lambda^{-6}): & \frac{A^{(3)}}{8} \pi^2\Box^3\pi^2\\
        {\cal O}(\Lambda^{-8}): & \frac{A^{(4)}}{8} \pi^2\Box^4\pi^2\\
        {\cal O}(\Lambda^{-10}): & \frac{A^{(5)}}{8}\pi^2\Box^5\pi^2\\
        {\cal O}(\Lambda^{-12}): & \frac{A_A^{(6)}}{8}\pi^2\Box^6\pi^2 \qquad \frac{A_B^{(6)}}{4!} \pi \text{Tr}(\Delta^2\pi)^3\\
        {\cal O}(\Lambda^{-14}): & \frac{A^{(7)}}{8} \pi^2\Box^7\pi^2\\
        {\cal O}(\Lambda^{-16}): & \frac{A_A^{(8)}}{8}\pi^2\Box^8\pi^2 \qquad \frac{A_B^{(8)}}{8} \text{Tr}(\Delta^2\pi)^4
    \end{array}
    \end{flalign*}
    \item \textbf{Six Fields}
    \begin{flalign*}
    \begin{array}{ll}
        {\cal O}(\Lambda^{-6}):& \frac{C^{(2)}}{4!\,2} \pi^4 \Box^2 \pi^2\\
        {\cal O}(\Lambda^{-8}):& \frac{C_A^{(3)}}{4!\,2} \pi^4 \Box^3 \pi^2 \qquad \frac{C_B^{(3)}}{2 \, 3! \, 3!} \pi^3 \Box^3 \pi^3\\
        {\cal O}(\Lambda^{-10}): &\frac{C_A^{(4)}}{4!\,2} \pi^4 \Box^4 \pi^2 \qquad \frac{C_B^{(4)}}{2^4} \pi^2 (\Box^2 \pi^2)^2 \qquad \frac{C_C^{(4)}}{3!\, 2} \pi^3 \Box^2\( \pi \Box^2\pi^2\)\qquad \frac{C_D^{(4)}}{2 \, 3! \, 3!} \pi^3 \Box^4 \pi^3\\
        {\cal O}(\Lambda^{-12}):& \frac{C_A^{(5)}}{4!\,2} \pi^4 \Box^5 \pi^2 \qquad \frac{C_B^{(5)}}{2^3} \pi^2(\Box^2 \pi^2)\Box^3 \pi^2 \qquad \frac{C_C^{(5)}}{2^4} (\Box\pi^2) (\Box^2\pi^2)^2 \\ 
        & \frac{C_D^{(5)}}{3!\, 2} \pi^3 \Box^2\( \pi \Box^3\pi^2\) \qquad \frac{C_E^{(5)}}{2 \, 3! \, 3!} \pi^3 \Box^5 \pi^3\\
        {\cal O}(\Lambda^{-14}):& \frac{C_A^{(6)}}{4!\,2} \pi^4 \Box^6\pi^2 \qquad \frac{C_B^{(6)}}{2^3} \pi^2(\Box^2 \pi^2)(\Box^4 \pi^2) \qquad \frac{C_C^{(6)}}{2^4} \pi^2(\Box^3 \pi^2)^2 \qquad \frac{C_D^{(6)}}{2^3} (\Box \pi^2) (\Box^2\pi^2) \Box^3\pi^2 \\
        &\frac{C_E^{(6)}}{3!\,2^3} (\Box^2\pi^2)^3 \qquad \frac{C_F^{(6)}}{3!\, 2} \pi^3 \Box^2\( \pi \Box^4\pi^2\) \qquad \frac{C_G^{(6)}}{3!\,2} \pi^3 \Box^3\( \pi \Box^3\pi^2\) \qquad \frac{C_H^{(6)}}{3!\, 2} \pi^3 \Box^4\( \pi \Box^2\pi^2\) \\
        &\frac{C_I^{(6)}}{2^3} \pi (\Box^2\pi^2) \Box^2\( \pi \Box^2\pi^2\) \qquad \frac{C_J^{(6)}}{2 \, 3! \, 3!} \pi^3 \Box^6 \pi^3 \qquad \frac{C_K^{(6)}}{3! \, 3!} \pi^3 \text{Tr}(\Delta^2\pi)^3 \\
        &\frac{C_L^{(6)}}{3!}\text{Tr}(\widetilde{\Delta} \pi)^3 \qquad  \frac{C_M^{(6)}}{2^2} \pi^2 \text{Tr} (\widetilde{\widetilde{\Delta}}\pi)^2
    \end{array}&&
    \end{flalign*}
\end{itemize}
Their associated momentum space representation is given by
\begin{eqnarray}
    &&P^{(2)}= \frac{1}{48} \sum_{\sigma \in S_6} \(-(p_i +p_j)^2\)^2 \hspace{0.8cm} P_A^{(3)}= \frac{1}{48} \sum_{\sigma \in S_6}\(-(p_i +p_j)^2\)^3 \hspace{0.8cm} P_A^{(4)}= \frac{1}{48} \sum_{\sigma \in S_6} \(-(p_i +p_j)^2\)^4 \nn\\
    &&P_B^{(3)}= \frac{1}{72} \sum_{\sigma \in S_6} \(-(p_i+p_j+p_k)^2\)^3 \hspace{1cm} P_B^{(4)}= \frac{1}{16} \sum_{\sigma \in S_6} \(-(p_i +p_j)^2\)^2\(-(p_k+p_l)^2\)^2\nn\\
    &&P_C^{(4)}= \frac{1}{12} \sum_{\sigma \in S_6} \(-(p_i +p_j)^2\)^2\(-(p_i+p_j+p_k)^2\)^2 \hspace{1cm} P_D^{(4)}= \frac{1}{72} \sum_{\sigma \in S_6} \(-(p_i+p_j+p_k)^2\)^4 \nn \\
    &&P_A^{(5)}= \frac{1}{48} \sum_{\sigma \in S_6} \(-(p_i +p_j)^2\)^5 \hspace{1cm} P_B^{(5)}= \frac{1}{8} \sum_{\sigma \in S_6} \(-(p_i +p_j)^2\)^3 \(-(p_k+p_l)^2\)^2\nn\\
    &&P_C^{(5)}= \frac{1}{16} \sum_{\sigma \in S_6} \(-(p_i +p_j)^2\)^2\(-(p_k+p_l)^2\)^2 \(-(p_m+p_n)^2\)\nn\\
    &&P_D^{(5)}= \frac{1}{12} \sum_{\sigma \in S_6} \(-(p_i +p_j)^2\)^3 \(-(p_i+p_j+p_k)^2\)^2 \hspace{1cm} P_E^{(5)}= \frac{1}{72} \sum_{\sigma \in S_6} \(-(p_i+p_j+p_k)^2\)^5\nn\\
    &&P_A^{(6)}= \frac{1}{48} \sum_{\sigma \in S_6} \(-(p_i +p_j)^2\)^6 \hspace{1cm} 
    P_D^{(6)}= \frac{1}{8} \sum_{\sigma \in S_6} \(-(p_i +p_j)^2\)^3 \(-(p_k+p_l)^2\)^2 \(-(p_m+p_n)^2\)\nn \\
    &&P_B^{(6)}= \frac{1}{8} \sum_{\sigma \in S_6} \(-(p_i +p_j)^2\)^4 \(-(p_k+p_l)^2\)^2 \hspace{1cm} 
    P_C^{(6)}= \frac{1}{16} \sum_{\sigma \in S_6} \(-(p_i +p_j)^2\)^3 \(-(p_k+p_l)^2\)^3\nn\\
    &&P_E^{(6)}= \frac{1}{48} \sum_{\sigma \in S_6} \(-(p_i +p_j)^2 \)^2 \(-(p_k+p_l)^2\)^2 \(-(p_m+p_n)^2\)^2 \nn\\
    &&P_F^{(6)}= \frac{1}{12} \sum_{\sigma \in S_6}\(-(p_i +p_j)^2\)^4 \(-(p_i+p_j+p_k)^2\)^2 \nn\\
    &&P_G^{(6)}= \frac{1}{12} \sum_{\sigma \in S_6} \(-(p_i +p_j)^2\)^3 \(-(p_i+p_j+p_k)^2\)^3\nn
\end{eqnarray}
\begin{eqnarray}
    &&P_H^{(6)}= \frac{1}{12} \sum_{\sigma \in S_6} \(-(p_i +p_j)^2\)^2 \(-(p_i+p_j+p_k)^2\)^4 \hspace{1cm} 
    P_J^{(6)}= \frac{1}{72} \sum_{\sigma \in S_6} \(-(p_i+p_j+p_k)^2\)^6 \nn\\
    &&P_I^{(6)}= \frac{1}{8} \sum_{\sigma \in S_6} \(-(p_i +p_j)^2\)^2 \(-(p_i+p_j+p_k)^2\)^2 \(-(p_i+p_j+p_k+p_l)^2\)^2 \nn\\
    &&P_K^{(6)}= \frac{1}{36} \sum_{\sigma \in S_6} \(-(p_i+p_j)^2\)^2\(-(p_j+p_k)^2\)^2\(-(p_k+p_i)^2\)^2\nn\\
    &&P_L^{(6)}= \frac{1}{6} \sum_{\sigma \in S_6}(p_i+p_j)^2(p_j+p_k)^2(p_k+p_i)^2(p_i+p_l)^2(p_j+p_m)^2(p_k+p_n)^2\nn\\
    &&P_M^{(6)}= \frac{1}{4} \sum_{\sigma \in S_6}\(-(p_i+p_j)^2\)^2\(-(p_i+p_k)^2\)^2\(-(p_k+p_l)^2\)^2\nn
\end{eqnarray}

In addition to projecting six-point contact terms, one must also account for differences in the contributions that arise from exchange diagrams, following the subtraction procedure discussed in \ref{appendix explicit polynomials}. 

Next we project the shift-symmetric six-point interactions given in appendix \ref{appendix basis EFT interactions} onto the basis used in \cite{Kremminger:2026edr}. Doing so allows us to compare the EFT constraints that arise from the considered UV completion \eqref{lagrangian N higgs} with the model considered in \cite{Kremminger:2026edr}. Note that we include a factor of $2^n$ on the left, which is necessary to complete the inner product $p\cdot q$ of massless on-shell momenta into squares.
\begin{eqnarray}
    &&2^3\[\frac{1}{3! \, 2^3} (\partial \pi)^2 (\partial \pi)^2 (\partial \pi)^2\]\rightarrow \frac{1}{3}\(\frac{1}{4!\,2} \pi^4 \Box^3 \pi^2 \)-\frac{1}{3}\(\frac{1}{2 \, 3! \, 3!} \pi^3 \Box^3 \pi^3\)\nn\\
    &&2^4\[\frac{1}{2^4} (\partial^{(2)} \pi)^2 (\partial \pi)^2 (\partial \pi)^2\]\rightarrow \frac{1}{2}\(\frac{1}{4!\,2} \pi^4 \Box^4 \pi^2\) + \(\frac{1}{2^4} \pi^2 (\Box^2 \pi^2)^2\) -\frac{1}{2} \( \frac{1}{2\, 3!} \pi^3 \Box^2\( \pi \Box^2\pi^2\)\)\nn\\
    &&2^4\[\frac{1}{2^3} (\partial_{\mu \nu} \pi \partial^\mu \pi \partial^\nu \pi)^2\]\rightarrow \frac{1}{2}\(\frac{1}{2^4} \pi^2 (\Box^2 \pi^2)^2\)- \frac{1}{4} \(\frac{1}{2\, 3!} \pi^3 \Box^2\( \pi \Box^2\pi^2\)\)+ \frac{1}{4} \(\frac{1}{2 \, 3! \, 3!} \pi^3 \Box^4 \pi^3\)\nn\\
    &&2^5\[\frac{1}{2^4} (\partial^{(2)} \pi)^2 (\partial^{(2)} \pi)^2 (\partial \pi)^2\]\rightarrow \(\frac{1}{2^4} (\Box\pi^2) (\Box^2\pi^2)^2\) \nn\\
    &&2^5\[\frac{1}{2^4} (\partial^{(3)} \pi)^2 (\partial \pi)^2 (\partial \pi)^2\]\rightarrow \frac{1}{2} \(\frac{1}{4!\,2} \pi^4 \Box^5 \pi^2\) + \frac{1}{2}\(\frac{1}{2^3} \pi^2(\Box^2 \pi^2)\Box^3 \pi^2\)-\frac{1}{2}\(\frac{1}{2 \, 3!} \pi^3 \Box^2\( \pi \Box^3\pi^2\)\) \nn\\
    &&2^5\[\frac{1}{3! \, 2} (\partial_{\mu \nu} \pi \partial^\mu \pi \partial^\nu \pi) \, \text{tr} (\partial^{(2)}\pi)^3\]\rightarrow -\frac{2}{15} \(\frac{1}{4!\,2} \pi^4 \Box^5 \pi^2\)- \frac{1}{6} \(\frac{1}{2^3} \pi^2(\Box^2 \pi^2)\Box^3 \pi^2\)\nn\\
    && \hspace{2cm} +\frac{1}{2} \(\frac{1}{2^4} (\Box\pi^2) (\Box^2\pi^2)^2\) + \frac{1}{6}\(\frac{1}{2 \, 3!} \pi^3 \Box^2\( \pi \Box^3\pi^2\)\) -\frac{1}{30} \(\frac{1}{2 \, 3! \, 3!} \pi^3 \Box^5 \pi^3\)\nn\\
    &&2^6 \[\frac{1}{2^4} (\partial^{(4)} \pi)^2 (\partial \pi)^2 (\partial \pi)^2\]\rightarrow \frac{1}{2}\(\frac{1}{4!\,2} \pi^4 \Box^6\pi^2\)+\frac{1}{2}\(\frac{1}{2^3} \pi^2(\Box^2 \pi^2)(\Box^4 \pi^2)\)-\frac{1}{2}\(\frac{1}{2 \, 3!} \pi^3 \Box^2\( \pi \Box^4\pi^2\)\)\nn\\
    &&2^6\[\frac{1}{2^3} (\partial^{(3)} \pi)^2 (\partial^{(2)} \pi)^2 (\partial \pi)^2\] \rightarrow \(\frac{1}{2^3} (\Box \pi^2) (\Box^2\pi^2) \Box^3\pi^2\)\nn\\
    &&2^6\[\frac{1}{3! \, 2^3} (\partial^{(2)} \pi)^2 (\partial^{(2)} \pi)^2 (\partial^{(2)} \pi)^2\] \rightarrow \(\frac{1}{3!\, 2^3} (\Box^2\pi^2)^3\)\nn
\end{eqnarray}
\begin{eqnarray}
    &&2^6\[\frac{1}{3! \, 2} (\partial^{(3)} \pi)^2 (\partial_{\mu \nu \rho} \pi \partial^\mu \pi \partial^\nu \pi \partial^\rho \pi)\]\rightarrow -\frac{1}{3}\(\frac{1}{4!\,2} \pi^4 \Box^6\pi^2\)- \frac{1}{2}\(\frac{1}{2^3} \pi^2(\Box^2 \pi^2)(\Box^4 \pi^2)\) \nn\\
    &&\hspace{1.5cm} + \frac{1}{3}\(\frac{1}{2^4} \pi^2(\Box^3 \pi^2)^2\) +\frac{1}{2}\(\frac{1}{2^3} (\Box \pi^2) (\Box^2\pi^2) \Box^3\pi^2\)+\frac{1}{2}\(\frac{1}{2 \, 3!} \pi^3 \Box^2\( \pi \Box^4\pi^2\)\)\nn\\
    &&\hspace{1.5cm} -\frac{1}{6}\(\frac{1}{2 \, 3!} \pi^3 \Box^3\( \pi \Box^3\pi^2\)\)\nn\\
    &&2^6\[\frac{1}{2^2} (\partial^{(2)} \pi)^2 \, \text{tr}(\Delta\pi)^2\]\rightarrow \frac{1}{3}\(\frac{1}{4!\,2} \pi^4 \Box^6\pi^2\)+\frac{2}{3} \(\frac{1}{2^3} \pi^2(\Box^2 \pi^2)(\Box^4 \pi^2)\) -\frac{2}{3} \(\frac{1}{2^4} \pi^2(\Box^3 \pi^2)^2\)\nn\\
    &&\hspace{1.5cm}-\frac{2}{3}\(\frac{1}{2^3} (\Box \pi^2) (\Box^2\pi^2) \Box^3\pi^2\)+ 3 \(\frac{1}{3!\, 2^3} (\Box^2\pi^2)^3\)- \frac{1}{2} \(\frac{1}{2 \, 3!} \pi^3 \Box^2\( \pi \Box^4\pi^2\)\)\nn\\
    &&\hspace{1.5cm} +\frac{1}{3}\(\frac{1}{2 \, 3!} \pi^3 \Box^3\( \pi \Box^3\pi^2\)\)-\frac{1}{6}\(\frac{1}{2 \, 3!} \pi^3 \Box^4\( \pi \Box^2\pi^2\)\)\nn\\
    &&2^6\[\frac{1}{2} (\partial_{\mu \nu\rho} \pi \partial^{\mu\nu} \pi \partial^\rho \pi)^2\]\rightarrow -\(\frac{1}{2^3} \pi^2(\Box^2 \pi^2)(\Box^4 \pi^2)\) +\(\frac{1}{2^3} (\Box \pi^2) (\Box^2\pi^2) \Box^3\pi^2\)\nn\\
    &&\hspace{1.5cm} +\(\frac{1}{8} \pi (\Box^2\pi^2) \Box^2\( \pi \Box^2\pi^2\)\)\nn\\
    &&2^6\[\frac{1}{4} \text{tr}(\Delta\pi \cdot \partial^{(2)} \pi)^2\]\rightarrow -\frac{5}{24}\(\frac{1}{4!\,2} \pi^4 \Box^6\pi^2\)-\frac{5}{24}\(\frac{1}{2^3} \pi^2(\Box^2 \pi^2)(\Box^4 \pi^2)\) + \frac{2}{9} \(\frac{1}{2^4} \pi^2(\Box^3 \pi^2)^2\) \nn\\
    &&\hspace{1.5cm} +\frac{1}{3}\(\frac{1}{2^3} (\Box \pi^2) (\Box^2\pi^2) \Box^3\pi^2\) - \frac{3}{4} \(\frac{1}{3!\, 2^3} (\Box^2\pi^2)^3\)+\frac{1}{4}\(\frac{1}{2 \, 3!} \pi^3 \Box^2\( \pi \Box^4\pi^2\)\)\nn\\
    &&\hspace{1.5cm}-\frac{1}{9}\(\frac{1}{2 \, 3!} \pi^3 \Box^3\( \pi \Box^3\pi^2\)\)-\frac{1}{24}\(\frac{1}{2 \, 3!} \pi^3 \Box^4\( \pi \Box^2\pi^2\)\) +\frac{1}{9}\(\frac{1}{{2 \, 3! \, 3!}} \pi^3 \Box^6 \pi^3\)+\(\frac{1}{3!}\text{Tr}(\widetilde{\Delta} \pi)^3\)\nn\\
    &&2^6\[\frac{1}{3!\, 3! \, 2} \(\text{tr} (\partial^{(2)}\pi)^3\)^2\]\rightarrow-\frac{1}{6}\(\frac{1}{2^3} \pi^2(\Box^2 \pi^2)(\Box^4 \pi^2)\)-\frac{1}{9}\(\frac{1}{2^4} \pi^2(\Box^3 \pi^2)^2\)\nn\\
    &&\hspace{1.5cm}+\frac{1}{6}\(\frac{1}{2^3} (\Box \pi^2) (\Box^2\pi^2) \Box^3\pi^2\)+\frac{1}{18}\(\frac{1}{2 \, 3!} \pi^3 \Box^3\( \pi \Box^3\pi^2\)\) -\frac{1}{12} \(\frac{1}{2 \, 3!} \pi^3 \Box^4\( \pi \Box^2\pi^2\)\)\nn\\
    &&\hspace{1.5cm}+\frac{1}{4}\(\frac{1}{8} \pi (\Box^2\pi^2) \Box^2\( \pi \Box^2\pi^2\)\) +\frac{1}{36}\(\frac{1}{{2 \, 3! \, 3!}} \pi^3 \Box^6 \pi^3\)\nn
\end{eqnarray}

By collecting terms we can infer the resulting map on the space of coupling constants, where we account for the shifts \eqref{compare light between basis} that arise through having distinct four-point interactions. At fourth order, for example, we have
\begin{equation}
   2^4 
   \begin{pmatrix}
        C_A^{(4)}\\
        C_B^{(4)}\\
        C_C^{(4)}\\
        C_D^{(4)}\\
    \end{pmatrix}=
    \begin{pmatrix}
        \frac{1}{2} & 0\\
        1 &\frac{1}{2}\\
        -\frac{1}{2}&-\frac{1}{4}\\
        0&\frac{1}{4}
    \end{pmatrix} \cdot 
    \begin{pmatrix}
        c_A^{(4)}\\
        c_B^{(4)}
    \end{pmatrix}
    +a^{(2)} a^{(3)} 
    \begin{pmatrix}
        2\\
        6\\
        -2\\
        1
    \end{pmatrix}.
\end{equation}
The only coefficient that enters the derived bounds is $c_B^{(4)}$, which can be straightforwardly expressed in terms of the new basis couplings from the last line of the above equation. 

Similarly, at fifth order, we obtain the following.
\begin{equation}
   2^5
   \begin{pmatrix}
        C_A^{(5)}\\
        C_B^{(5)}\\
        C_C^{(5)}\\
        C_D^{(5)}\\
        C_E^{(5)}
    \end{pmatrix}=
    \begin{pmatrix}
        0&\frac{1}{2}&-\frac{2}{15}\\
        0& \frac{1}{2}&-\frac{1}{6}\\
        1&0&\frac{1}{2}\\
        0&-\frac{1}{2}&\frac{1}{6}\\
        0&0& -\frac{1}{30}
    \end{pmatrix}\cdot
    \begin{pmatrix}
        c_A^{(5)}\\
        c_B^{(5)}\\
        c_C^{(5)}
    \end{pmatrix}+a^{(2)}a^{(4)}
    \begin{pmatrix}
        \frac{6}{5}\\
        \frac{3}{2}\\
        -\frac{1}{2}\\
        -1\\
        \frac{3}{10}
    \end{pmatrix}+(a^{(3)})^2
    \begin{pmatrix}
        \frac{3}{5}\\
        3\\
        0\\
        -1\\
        \frac{2}{5}
    \end{pmatrix},
\end{equation}
which we use to solve for $c_C^{(5)}$ in terms of $C_E^{(5)}$. Since there are many more interactions to be considered at sixth order, the analogous equation becomes significantly bigger. We nonetheless list it for completeness.
\begin{equation}
2^{6}
\begin{pmatrix}
C_A^{(6)} \\ C_B^{(6)} \\ C_C^{(6)} \\ C_D^{(6)} \\
C_E^{(6)} \\ C_F^{(6)} \\ C_G^{(6)} \\ C_H^{(6)} \\
C_I^{(6)} \\ C_J^{(6)} \\ C_K^{(6)} \\ C_L^{(6)} \\ C_M^{(6)}
\end{pmatrix}
=
\begin{pmatrix}
 \tfrac12 & 0 & 0 & -\tfrac13 &  \tfrac13 &  0 & -\tfrac{5}{24} & 0\\
 \tfrac12 & 0 & 0 & -\tfrac12 &  \tfrac23 & -1 & -\tfrac{5}{24} & -\tfrac16\\
 0        & 0 & 0 &  \tfrac13 & -\tfrac23 &  0 &  \tfrac29      & -\tfrac19\\
 0        & 1 & 0 &  \tfrac12 & -\tfrac23 &  1 &  \tfrac13      &  \tfrac16\\
 0        & 0 & 1 &  0        &  3        &  0 & -\tfrac34      & 0 \\
-\tfrac12 & 0 & 0 &  \tfrac12 & -\tfrac12 &  0 &  \tfrac14      & 0 \\
 0        & 0 & 0 & -\tfrac16 &  \tfrac13 &  0 & -\tfrac19      &  \tfrac{1}{18} \\
 0        & 0 & 0 &  0        & -\tfrac16 &  0 & -\tfrac{1}{24} & -\tfrac{1}{12} \\
 0        & 0 & 0 &  0        &  0        &  1 &  0             &  \tfrac14    \\
 0        & 0 & 0 &  0        &  0        &  0 &  \tfrac19      &  \tfrac{1}{36} \\
 0        & 0 & 0 &  0        &  0        &  0 &  0             & 0 \\
 0        & 0 & 0 &  0        &  0        &  0 &  1             & 0 \\
 0        & 0 & 0 &  0        &  0        &  0 &  0             & 0
\end{pmatrix}
\begin{pmatrix}
c_A^{(6)} \\ c_B^{(6)} \\ c_C^{(6)} \\ c_D^{(6)} \\
c_E^{(6)} \\ c_F^{(6)} \\ c_G^{(6)} \\ c_H^{(6)}
\end{pmatrix}
+
a^{(2)}a^{(5)}
\begin{pmatrix}
2 \\ 3 \\ -4 \\ 2 \\ 0 \\ -\tfrac52 \\ 2 \\ -\tfrac12 \\
1 \\ 0 \\ 0 \\ 0 \\ 0
\end{pmatrix}
+
a^{(3)}a^{(4)}
\begin{pmatrix}
0 \\ -1 \\ 0 \\ 4 \\ 0 \\ -\tfrac12 \\ 1 \\ -\tfrac12 \\
3 \\ 0 \\ 0 \\ 0 \\ 0
\end{pmatrix}.
\end{equation}
After subtracting the exchange contributions, we can recover the original couplings $c_I^{(n)}$ from choosing eight linearly independent rows, spanning an invertible square matrix. As long as the $C_I^{(n)}$ fulfil all of the equations above, every choice of square matrix gives the same result.

\bibliographystyle{JHEP}
\bibliography{biblio.bib}

\end{document}